# Elucidating the Structural, Electronic, Mechanical, Optical and Thermoelectric Properties of columnar-ordered halide double perovskite, $Cs_2AgPdBr_5$: A DFT Approach

Heena[†,1], Vineet Kumar Pandey[†,2], Anver Aziz[1], B.L. Ahuja[3], Sung Gu Kang[4], C S Praveen[5], Syed Rashid Ahmad[*,1], K.C. Bhamu[*,6]

[1]Department of Physics, Jamia Millia Islamia, New Delhi 110025, India

[2]Govt Naveen College Janakpur, MCB Chhattisgarh 497778, India

[3]Office of Vice-Chancellor, Bodoland University, Kokrajhar 783370, Assam

[4]School of Chemical Engineering, University of Ulsan, Daehak-ro 93, Nam-gu, Ulsan 44160, Republic of Korea

[5]International School of Photonics, Cochin University of Science and Technology, Cochin, Kerala, 682022, India

[6]Department of Physics, SLAS, Mody University of Science and Technology, Lakshmangarh, Sikar, Rajasthan, 332311, India

[†]*These authors contributed equally*

[*]*Corresponding Author*: srahmad@jmi.ac.in , kcbhamu85@gmail.com

## Abstract

Recently a novel family of halide double perovskites, B-site columnar ordered $A_2B(I)B(II)X_5$, has opened new possibilities of their use in optoelectronic and thermoelectric devices. We present $Cs_2AgPdBr_5$, a double perovskite that exhibits significantly enhanced charge-transport properties along a specific crystallographic direction, owing to its distinctive structural arrangement. It crystallizes in a tetragonal structure (space group P4/mmm), where two nonequivalent crystallographic B-sites adopt a columnar ordering, resulting in distorted octahedra. The calculated band gap value using the screened Coulomb potential HSE06 is found to be 1.35 eV. This moderate bandgap along with the presence of highly degenerate bands contribute to enhancing the Seebeck coefficient. Due to the localized density of states near the Fermi level, significant absorption occurs in the visible region showing absorption peak at $4.4x10^5$ $cm^{-1}$. We demonstrate that such structural anisotropy and local distortion suppress the lattice thermal conductivity. At 300 K, the value of $\kappa_l$ is 0.43 $Wm^{-1}K^{-1}$, which is further elaborated along with other favorable conditions enhancing potential use of $Cs_2AgPdBr_5$ as a highly efficient thermoelectric material. Our calculations for n-type doping show a maximum room temperature value of ZT to be 0.809 at the chemical potential of 1.64 eV ($\sim 7\times10^{21}$ $cm^{-3}$). Our study discloses $Cs_2AgPdBr_5$ as a promising candidate for photovoltaic and high efficiency thermoelectric devices.

**Graphical TOC**

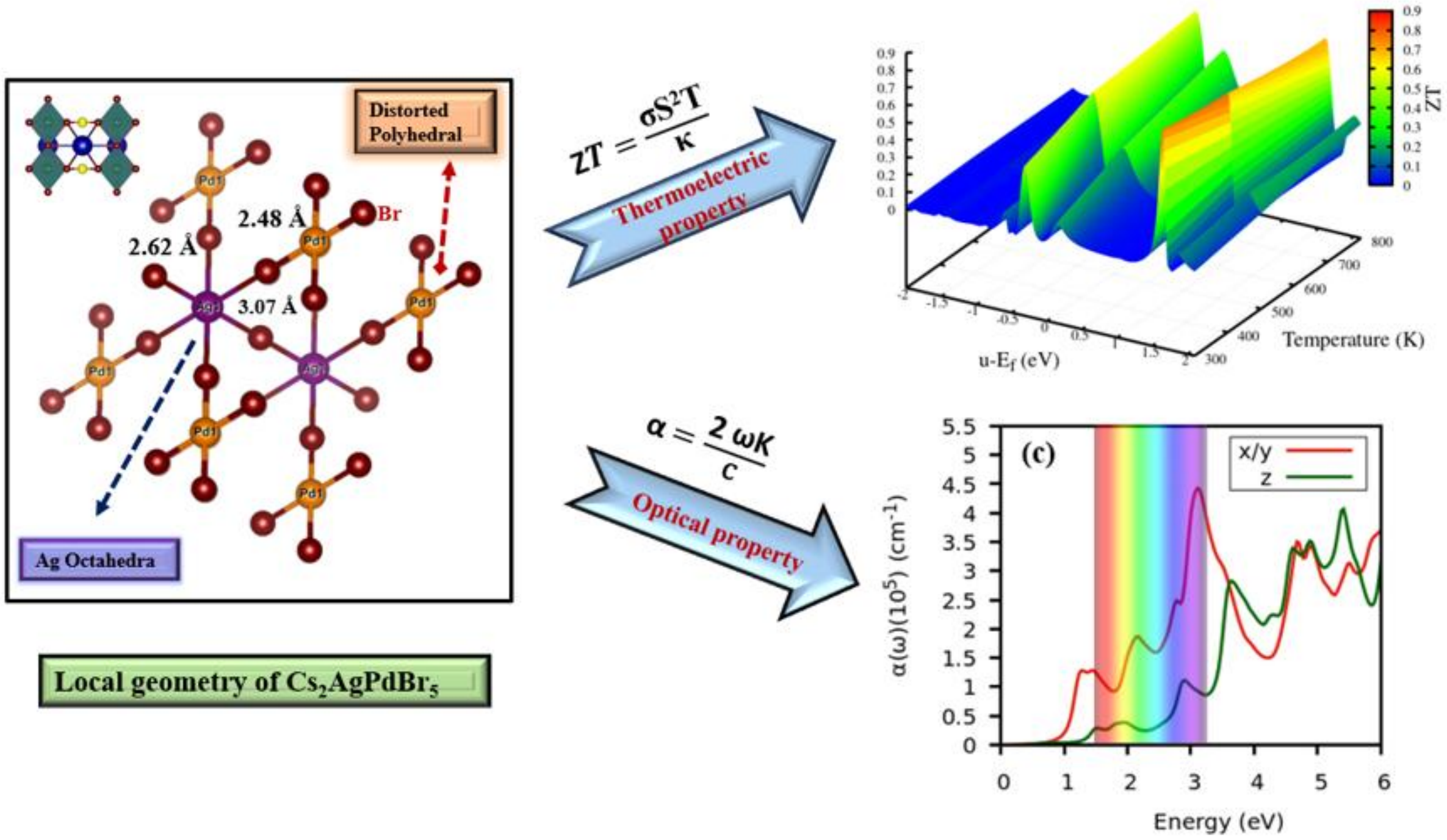

## 1. Introduction

A long-standing objective in addressing the global energy crisis is the utilization of sustainable and renewable energy sources[1–3]. In addition to the usage of solar and wind energy, one promising approach involves converting waste heat into electrical energy using thermoelectric generators. This process primarily depends on high-performing thermoelectric materials capable of efficiently generating electricity from heat without wastage. Benefits of the thermoelectric generators include their robustness, durability, scalability, compact size, and the absence of moving components[4–6]. A wide range of materials has been investigated for thermoelectric applications, including perovskites[7–9], chalcogenides[10–12], Heusler alloys[13–15], layered materials[16–18], Skutterudites[19], and Zintl Phases[20,21]. Each of these material classes possesses unique properties, making them promising candidates for waste heat management. Among them, perovskites have attracted considerable attention owing to their high electronic dimensionality, structural versatility, high crystal symmetry, and favorable electronic configuration[22,23]. Lead halide perovskites have been extensively studied in recent years as they offer exceptional optoelectronic and thermoelectric capabilities[24–27]. The use of organic-inorganic lead halide perovskites (LHP) in optoelectronic[28–30] and thermoelectric[31–33] devices has increased significantly because of their structural tunability, high carrier concentration[34], and potential for an ultralow value of lattice thermal conductivity ($\kappa_l$)[32]. Despite their unique performance, their large-scale industrialization and the advancement in reliable electronic devices are limited due to the toxicity and chemical instability of Pb[35,36]. This led to investigations into alternative materials that do not have the drawbacks of lead but have similar optoelectronic and thermoelectric properties. Several classes of materials are being explored as potential replacements, including Heusler alloys, layered materials, chalcogenides, etc. Therefore, it is important to engineer novel lead-free perovskites that are sustainable and readily available. Numerous techniques have been used to overcome the toxicity and stability issues, including cation mixing[37], lead substitution[38–40] and the development of 2D perovskites[41].

This study focuses on a lead free halide perovskite for optical and thermoelectric applications. To overcome the drawbacks of lead toxicity/instability, it has been suggested to replace divalent Pb in the perovskite structure with a mixture of monovalent and trivalent cations ($A_2^{+1}B^{+}B^{3+}X_6^{-1}$)[42–44]. Halide double perovskites often have low electronic dimensionality and localized band edges, resulting in wide bandgaps and high carrier effective masses[24,26,45]. With their characteristic of [$BX_6$] octahedral tilting and rotation, the double perovskites and so-called vacancy-ordered double perovskites, exhibit strong lattice anharmonicity, resulting in ultralow thermal conductivity[9,31,46] which, favorably, serves as potential substitute for the traditional thermoelectric materials as PbS[47], PbTe[48], $Bi_2Te_3$[49]. Electronic and structural studies of double perovskites have shown that $In^{+}$, $Tl^{+}$, $Ag^{+}$ are suitable candidates for replacing $B^{+}$, although $Bi^{3+}$, $Sc^{3+}$ or $Sb^{3+}$ can provide electronic properties similar to lead halide perovskites[31,50], however double perovskites with $In^{+}$ is unstable[51], whereas $Tl^{+}$ is water-soluble and toxic[52]. Theoretical analysis has shown that the high symmetry and high electronic dimensionality[50,51] have a major impact on optoelectronic and thermoelectric properties of LHPs. B-site doping and alloying with various chemical elements are frequently employed to alter the electrical properties of halide double perovskite because of their significant impact on structure[43,53]. In commonly studied perovskites such as $Cs_2NaSbCl_6$[54], $Cs_2AgSbX_6$[55], $Cs_2AgInX_6$[56], $Cs_2AgBiX_6$ [X = Cl, Br, I][57], the octahedral arrangements, [$BX_6$] and [$B'X_6$], are isolated from each other and their connectivity leads to zero dimensionality (0D)[58]. They have the rock-salt configuration because of significant charge differences between B-site cations[59]. Increasing the connectivity of octahedra in halide double perovskites is expected to enhance electronic dimensionality and modify their characteristics. The wide family of double perovskites has recently been expanded with the successful synthesis of B-site columnar-ordered halide double perovskites $Cs_2BB'X_5$ (B = Ag, B' = Pd, Pt, X= Cl, Br) using solvothermal method[60]. Herein, we study the $Cs_2AgPdBr_5$ double halide perovskite. It has an indirect bandgap of 1.33 eV[54] and exhibits high anharmonicity and low value of lattice thermal conductivity but a thorough investigation of optical and thermoelectric properties still remains unexplored[61]. The high anharmonicity arising from anion vacancies, together with the structural anisotropy introduced by columnar ordering, motivates a comprehensive investigation of $Cs_2AgPdBr_5$ for potential optical and thermoelectric applications. In this work, we systematically investigate the structural, electronic, mechanical, optical, and thermoelectric properties of $Cs_2AgPdBr_5$ using density functional theory (DFT). In addition, the chemical bonding characteristics are analyzed to gain further insight into the fundamental properties of the material. The remainder of this paper is organized as follows. Section 2 describes the computational methodology. Section 3 presents and discusses the structural, electronic, mechanical, optical, and thermoelectric properties of $Cs_2AgPdBr_5$. Finally, the main conclusions are summarized in Section 4.

## 2. Computational Details

Structural, electronic and optical properties of $Cs_2AgPdBr_5$ perovskite is computed using the Quantum ESPRESSO (QE) code[62] with Perdew–Burke–Ernzerhof (PBE) parametrization[63] of the generalized gradient approximation (GGA). Optimized norm-conserving vanderbilt pseudopotentials together with plane wave basis set are employed to evaluate the electron–ion interactions[64]. The kinetic energy cutoff of the wave function and charge density is selected as 80 and 400 Ry, respectively. The Broyden Fletcher-Goldfarb-Shanno minimization procedure is used for the structural optimization[65]. The Monkhorst–Pack (MP)[66] type k-mesh of grid size $3×3×4$ is used for the Brillouin zone sampling for the geometry optimization and the self-consistent calculations. We used a denser $6×6×9$ k-mesh for the non-self-consistent calculations. The convergence threshold for the total energy is kept as $10^{-6}$ Ry. Since the PBE functional usually underestimates band gap value, we opted the hybrid functionals as Gau-PBE[67] and HSE06[68] for the band gap calculations. Elastic properties are computed with the Thermo_PW code[69] within the Voigt-Reuss-Hill approximation. The ELATE tool[70] is used to create 3D visualizations that demonstrate the directional variation in mechanical response. We employed LOBSTER package[71] to calculate the crystal orbital Hamilton population (COHP) to illustrate the bonding characteristics in $Cs_2AgPdBr_5$. In addition, Bader charge analysis is performed using the bader code from Henkelman group[72] to understand the charge transfer between different types of bonded atoms. BoltzTrap package[73] is utilized to compute the thermoelectric characteristic of $Cs_2AgPdBr_5$.

# 3. Results and Discussion

## 3.1 Structural Properties

The columnar-ordered double perovskite $Cs_2AgPdBr_5$, as depicted in Figure 1, crystallizes in a tetragonal structure with the space group P4/mmm (No. 123) and contains nine atoms in the primitive unit cell. The unique atomic arrangement within the unit cell distinguishes this material from conventional perovskites. The Ag atom is coordinated by six Br atoms, forming an $[AgBr_6]$ octahedron located at the corners of the unit cell, which are connected by square-planar $[PdBr_4]$ units. This geometry can be regarded as an octahedron with two anion vacancies, $[Pd\text{-}Br_4\square_2]$ ($\square$ = anion vacancy). Here, the cationic charge difference is reduced by using the divalent Pd cation instead of a trivalent cation, thereby stabilizing the structure. The calculated lattice parameters and bond lengths are in good agreement with the available experimental data, as shown in Table 1. To determine the structural stability of the columnar-ordered double perovskites, we computed the octahedral factor[74] ($\mu_{oct}$) and Goldschmidt tolerance factor[75] (t) as well as an additional tolerance factor ($\mathbb{T}_N$) as suggested by Bartel et al[76] given in Table 1.

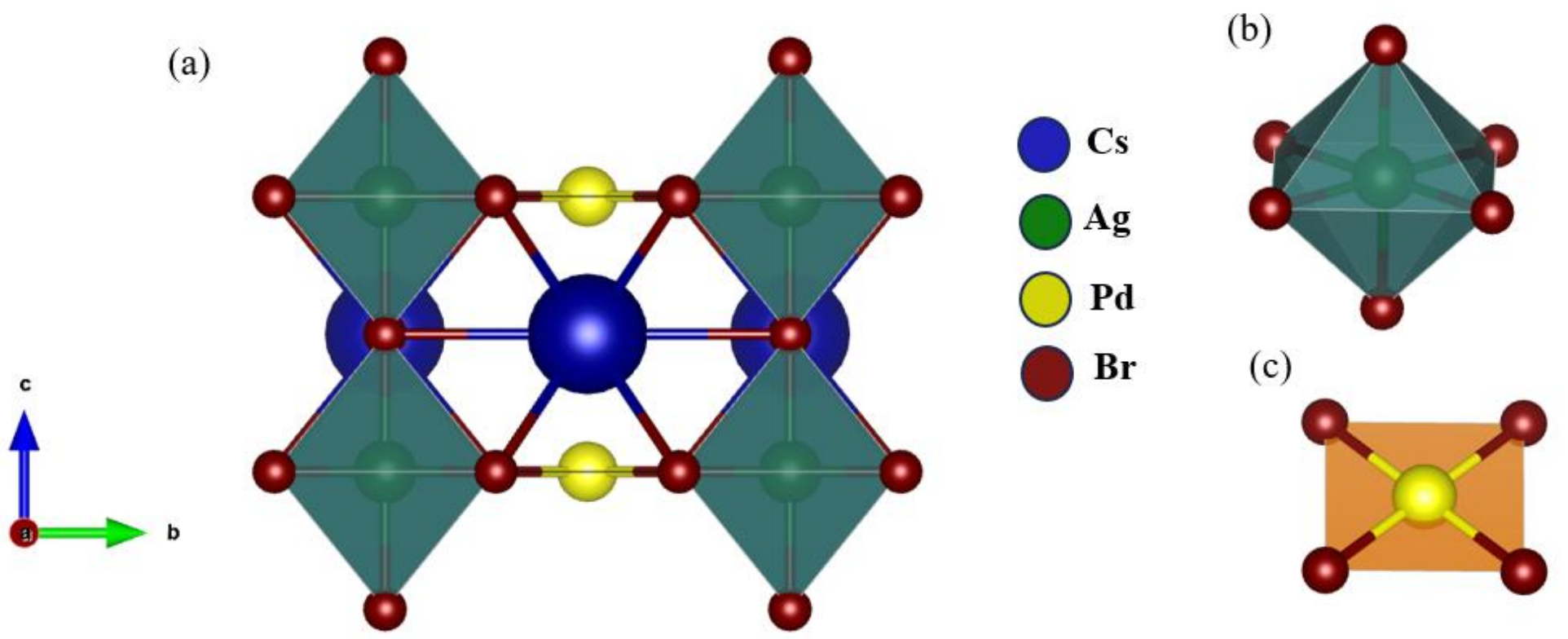

Figure 1. (a) Structural arrangement in columnar-ordered halide double perovskite of $Cs_2AgPdBr_5$ (b) layout of octahedra $[AgBr_6]$ and (c) layout of square planar $[PdBr_4]$.

Our calculated energy above the hull ($E_{Hull}$)[77] is 0.016 eV/atom and agrees with the experimental reports[54] on $Cs_2AgPdBr_5$ and the respective phase diagram is given in Supplementary Information (SI) (Figure S1). The theoretical X-ray diffraction (XRD) pattern for this compound is obtained using VESTA software package and given in Figure S2 of the SI. Our simulated XRD pattern is in good agreement with experimentally reported XRD patterns[54], validating the accuracy of our structural parameters, which in turn yield reliable electronic structure information.

## 3.2 Electronic Properties

We computed the band structure and density of states (DOS) as given in Figure 2. Electronic structure calculations are performed using both the PBE and hybrid functionals. Specifically, we employed two hybrid functionals: HSE06[68] (Heyd-Scuseria-Ernzerhof) and Gau-PBE (Gaussian-Perdue-Burke-Ernzerhof)[78]. All calculated bandgap values are compared with available experimental data, and the results are summarized in Table 2.

Table 1. Lattice constants, bond lengths along with various stability parameters (t, $\mu_{oct}$, $\mathbb{T}_N$) of $Cs_2AgPdBr_5$.

| Compound | Present data | Available data | |
| --- | --- | --- | --- |
| | | Exp[54] | DFT[79] |
| Lattice constant (Å) | a = 7.862<br>c = 5.246 | a = 7.751<br>c = 5.114 | a=7.87<br>c=5.24 |
| Bond length (Å) | Pd-Br = 2.48<br>Ag-Br(a)= 2.62<br>Ag-Br(e) = 3.07 | Pd-Br = 2.44<br>Ag-Br(a)= 2.56<br>Ag-Br(e) = 3.04 | Pd-Br = 2.48<br>Ag-Br(a)= 2.62<br>Ag-Br(e) = 3.08 |
| Goldschmidt tolerance factor (t) | 0.95 | - | - |
| Octahedral factor ($\mu_{oct}$) | 0.45 | - | - |
| New tolerance factor ($\mathbb{T}_N$) | 4.03 | - | - |

The HSE06 functional yields a band gap value of 1.35 eV for the studied perovskite, which closely matches the experimentally reported value of 1.33 eV[54]. As expected, the PBE functional underestimates the band gap, while Gau-PBE overestimates it, indicating the limitation of using a Gaussian function as the Coulomb potential in the exact exchange. Since the Gau-PBE significantly overestimates the gap and the HSE06 functional preserves the fine features of the band structure while simply opening the band gap, we rely on the PBE band structure for interpreting the electronic properties. The corresponding PBE band structure and projected density of states (PDOS) are shown in Figure 2(a & b) respectively.

From Figure 2(a), it is evident that the valence band curvature near the valence-band maximum (VBM) are relatively flat and degenerate, indicating the presence of heavy hole bands as shown in Table 2.

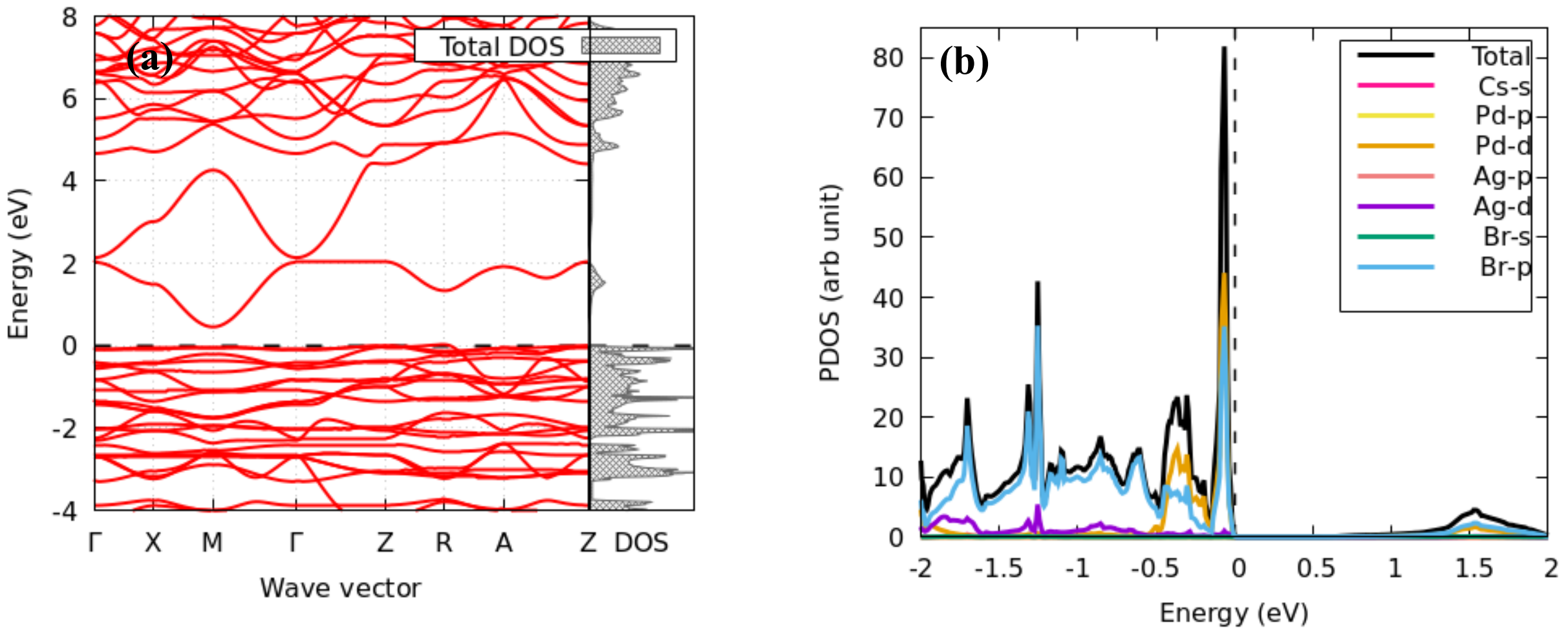

Figure 2. (a) PBE-derived band structure plotted along a high-symmetry path and total DOS, (b) Partial density of states of $Cs_2AgPdBr_5$. The fermi level ($E_f$) is set at zero.

The coexistence of nearly degenerate heavy and more dispersive hole bands facilitates a favorable balance between the Seebeck coefficient and electrical conductivity by simultaneously providing a high density of states and enhanced carrier mobility. The nearly doubly degenerate valence-band valleys near the Z point predominantly originate from Pd-*d* orbitals, as confirmed by the projected density of states [Figure 2(b)]. This band degeneracy can enhance hole carriers by providing multiple equivalent channels and increasing the valence band density of states near the Fermi level[80]. In contrast, the lower conduction bands are considerably more dispersive, suggesting lower electron effective masses, and are primarily derived from Br-*p* orbitals, as shown in Figure 2(b). PDOS in Figure 2(b) shows that the VBM (located at R, k-point) is predominantly composed of Pd-*d*, Br-*p* and a minor contribution from Ag-*d* states. The conduction band minima located at M point, arises from the hybridization of Pd-*d* and Br-*p* orbitals. This significant orbital overlap indicates strong electronic interaction between Pd and Br atoms and suggests that their bonding has a predominantly covalent character which is also confirmed by electron localization function (Figure 6).

Table 2. Band gap ($E_g$), effective electron, and hole mass of $Cs_2AgPdBr_5$ along with available experimental and theoretical reported data.

| Bandgap (eV) (Calculated) $E_g$ | | | Bandgap (eV) (Ref) $E_g$ | | Effective mass (calculated) | | Effective mass (Ref) | |
| --- | --- | --- | --- | --- | --- | --- | --- | --- |
| PBE | Gau-PBE | HSE06 | HSE06 | Exp | $m_e^*/m_0$ | $m_h^*/m_0$ | $m_e^*/m_0$ | $m_h^*/m_0$ |
| 0.86 | 1.46 | 1.35 | 1.34[79]<br>1.51[54] | 1.33[54] | 0.47 | 0.59 | 0.33[81] | 0.55[81] |

Specific orbital contributions, including Ag ($4d_{z^2}$, 5s) and Pd ($4d_{xz}$, $4d_{x^2-y^2}$) to the VBM, and Ag (5s) and Pd ($4d_{xy}$) to the CBM are illustrated in Figure S3 of SI. The effective masses of electrons ($m_e^*$) and holes ($m_h^*$), were estimated using the relation $m^* = \hbar^2/(\partial^2 E/\partial k^2)$, where k is the wave vector and E is energy. The estimated effective masses are also given in Table 2.

## 3.3 Mechanical stability and lattice dynamics

The mechanical resilience of the material is evaluated using criteria defined by its crystal symmetry. This is essential for assessing the structural stability and mechanical integrity of a material under high-temperature conditions, where thermal stresses and enhanced atomic vibrations can promote deformation and structural instability. According to the crystal symmetry of the material under study, mechanical stability requires that the elastic constants satisfy the Born stability criteria given in Eq. 1[82]. The presently computed elastic constants are compiled in Table 3.

$$C_{11} > 0, C_{44} > 0, C_{66} > 0, C_{11} > |C_{12}|, \quad 2(C_{13})^2 < C_{33}(C_{11} + C_{12}) \qquad (1)$$

The ductile nature and mechanical softness of the studied perovskite are supported by the calculated values of Pugh's ratio (K=1.922>1.75) and Poisson’s ratio ($\boldsymbol{\nu}$=0.278>0.26), and Cauchy pressure (C=4.375>0). The universal anisotropy index ($A^U = 0.454 \neq 1$) indicates that $Cs_2AgPdBr_5$ is anisotropic in nature. The relatively high Vickers hardness ($H_v$ = 2.01 GPa) implies that the material exhibits notable resistance to localized plastic deformation under applied stress[83].

Table 3. Calculated elastic constants and other mechanical parameters of $Cs_2AgPdBr$

| Parameter with units | values |
| --- | --- |
| $C_{11}$ (GPa) | 28.98 |
| $C_{12}$ (GPa) | 10.68 |
| $C_{13}$ (GPa) | 11.81 |
| $C_{33}$ (GPa) | 35.20 |
| $C_{44}$ (GPa) | 6.305 |
| $C_{66}$ (GPa) | 10.95 |
| Bulk Modulus; B (GPa) | 16.56 |
| Young Modulus; E (GPa) | 22.02 |
| Shear Modulus; G (GPa) | 8.616 |
| Poisson Ratio; $\boldsymbol{v}$ | 0.278 |
| Pugh’s Ratio; K=B/G | 1.922 |
| Cauchy Pressure; C (GPa) | 4.375 |
| Universal Anisotropy; $A^U$ | 0.454 |
| Vickers Hardness; $H_v$ (GPa) | 2.010 |
| Machinability index; $u_m$ | 2.626 |
| Kleinman’s Parameter (ᵹ) | 0.511 |
| Longitudinal wave velocity; $V_l$ (m/s) | 2498.46 |
| Transverse wave velocity; $V_t$ (m/s) | 1384.65 |
| Average wave velocity; $V_m$ (m/s) | 1536.19 |
| Debye temp; $\theta_D$ (K) | 138.36 |

Additionally, the relatively high Machinability index ($u_m$ = 2.626) enhances its potential for industrial applications such as in the automotive and aerospace sectors[84,85]. The Kleinman's parameter (ᵹ = 0.511 > 0.5) indicates that the internal strain in the perovskites is predominantly due to bond stretching rather than bond bending[86]. To gain a deeper understanding of the anisotropic behavior of the material under study, we used the Elate code[70] to generate 3D contour plots of the Young modulus, shear modulus, linear compressibility, and Poisson ratio as displayed in Figure 3. The corresponding 2D projections are given in Figure S5. It is evident that all the constants, with the exception of linear compressibility, exhibit a significant deviation from the complete spherical shape. This further strengthens the anisotropic nature of $Cs_2AgPdBr_5$. Further, the sound velocities of $Cs_2AgPdBr_5$ are also calculated using the elastic constants and the respective values given in Table 3. These values are comparable with those of other reported columnar-ordered halide double perovskites[87]..

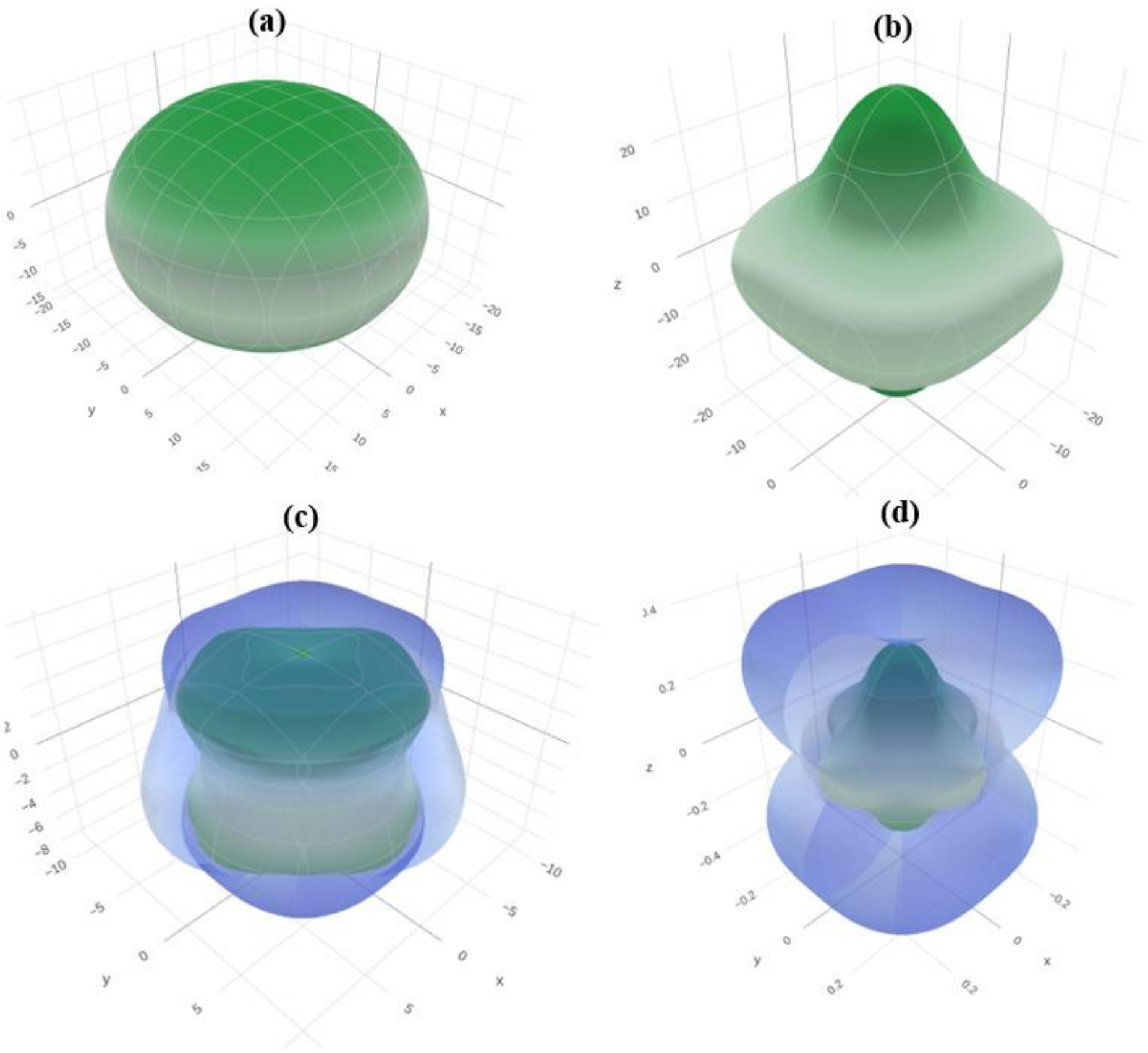

Figure 3. 3D contour plots of anisotropic surface figures of (a) linear compressibility, (b) Young’s modulus, (c) Shear modulus and (d) Poisson ratio of $Cs_2AgPdBr_5$.

## 3.4 Chemical bonding analysis

A comprehensive understanding of charge distribution and bonding nature within the unit cell can be obtained by combining Bader charge and Crystal Orbital Hamilton Population (COHP) analyses. The Bader charge analysis (Table 4) indicates that each Br atom gains electrons, whereas Cs, Pd, and Ag atoms act as electron donors. Consistent with this, Mulliken and Löwdin charge analyses (also reported in Table 4) show a similar trend, further supporting the Bader charge results. To explore the energetic aspects of the bonding, we present the COHP analysis obtained using the LOBSTER code. The crystal orbital Hamilton population (COHP) analysis reveals the hybridization of the cation and anion, which leads to antibonding states (positive pCOHP) just below the Fermi level and the Pd–Br interaction exhibits a more pronounced antibonding contribution than the Ag–Br interaction shown in Figure 4.

Table 4. Calculated Bader charge (BC), Mulliken charge (MC), Löwdin charge (LC) of constituents of $Cs_2AgPdBr_5$.

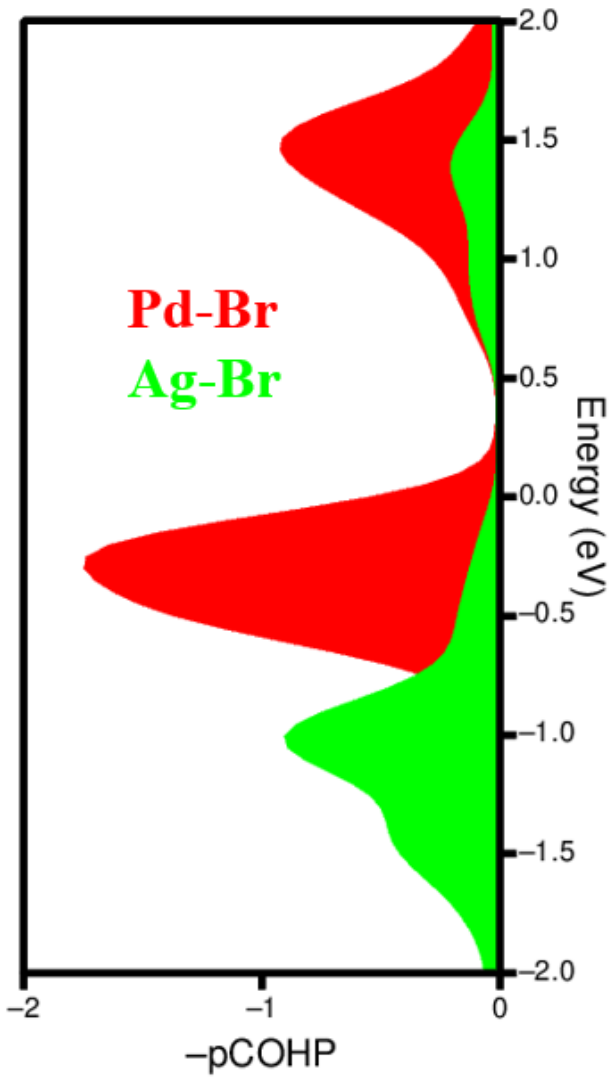

| Atom | Bader charge | Mulliken charge | Löwdin charge |
| --- | --- | --- | --- |
| Cs | 0.85 | 0.83 | 0.70 |
| Ag | 0.49 | 0.61 | 0.55 |
| Pd | 0.44 | 0.84 | 0.83 |
| Br | -0.52 | -0.62 | -0.55 |

Figure 4. Projected Crystal orbital Hamilton population for Pd-Br (red) and Ag-Br (green) interactions in $Cs_2AgPdBr_5$.

This observation is supported by the integrated crystal orbital Hamilton population (ICOHP) values obtained from LOBSTER, which are −0.73 and −1.19 eV per bond for the Pd–Br and Ag–Br interactions, respectively. The less negative ICOHP value of the Pd–Br bond indicates a weaker net bonding interaction compared with the Ag–Br bond. This weaker bond strength is consistent with the enhanced antibonding contribution observed in the COHP analysis and is likely associated with the distortion of the $[PdBr_4]$ coordination polyhedron, which reduces the effectiveness of Pd–Br orbital overlap. To further analyze bonding nature, we have plotted the total electronic charge density of $Cs_2AgPdBr_5$ in the (100) and (001) planes using Xcrysden[88] and as shown in Figure S4 of the SI, providing additional insights. Density contours in the (001) plane reveal pronounced charge accumulation between Pd and Br atoms, confirming the strong covalent character of the Pd-Br bond. In contrast, the spherical electron clouds around Cs and Ag atoms in the (100) plane suggest the formation of ionic bonds. This covalency is primarily attributed to Pd-Br hybridization, as evidenced by the PDOS plots in Figure 2b. The occupied antibonding states near the Fermi level weaken interatomic bonding, resulting in reduced bond stiffness and lattice softening. This soft lattice enhances anharmonic phonon interactions and increases phonon–phonon scattering, thereby suppressing lattice thermal conductivity. Similar strong lattice anharmonicity has been reported by Wang et al.[61], supporting the role of anharmonicity in limiting heat transport.

## 3.5 Vibrational Properties

Phonon dispersion curve (PDC) along with the projected density of states (PDOS) of phonons are displayed in Figure 5. The PDC at 0 K shows only one imaginary mode at ~10.14 $cm^{-1}$, indicating the dynamic instability of $Cs_2AgPdBr_5$ in the tetragonal phase at absolute zero temperature. However, previous studies on similar halide perovskites, for instance $Cs_2SnI_6$ by Jong et al.[89], have shown that anharmonic lattice dynamics and temperature induced phonon renormalization can stabilize the negative modes at elevated temperatures. Similar effects may be expected in $Cs_2AgPdBr_5$ as well, but require explicit temperature-dependent phonon calculations to confirm the case of our system. The PDC shows soft phonon modes, especially low frequency acoustic modes with a cutoff frequency of; ~ 40.8 $cm^{-1}$ steepness of both acoustic and optical phonon branches in the dispersion curve reflects anisotropic lattice dynamics in this perovskite. Consequently, an ultralow lattice thermal conductivity ($k_l$) is predicted for $Cs_2AgPdBr_5$ consistent with the observations of Wang et al..[61] . The phonon projected density of states (PDOS) shows a major contribution of Cs and Br with a minor contribution from Ag and Pd atoms. The rattling motion of Cs is evidenced by the pronounced peaks in the low frequency range. The highest optical phonon frequency (~ 286 $cm^{-1}$) supports the presence of strong phonon-phonon scattering reinforcing the predicted low lattice thermal conductivity $k_l$ .

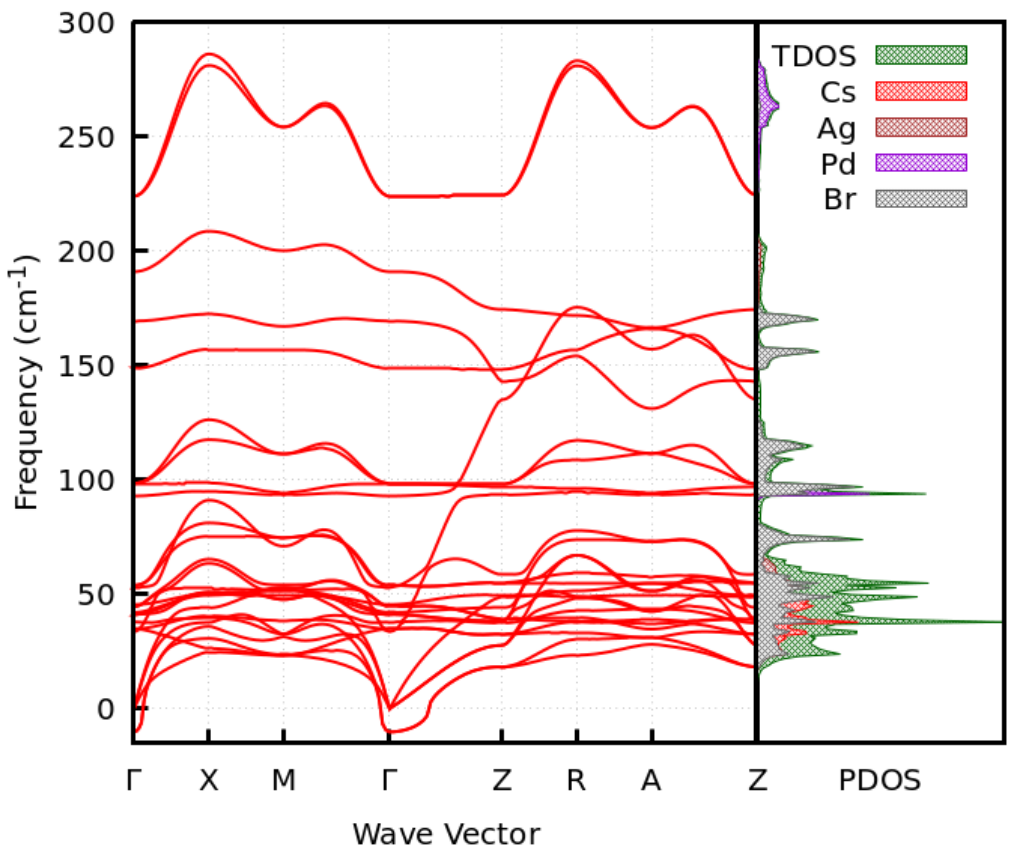

Figure 5. Phonon dispersion curves along with projected phonon density of states (PDOS) of $Cs_2AgPdBr_5$.

The electron localization function (ELF) as shown in Figure 6 illustrates the spatial distribution of electron density around each atom. It shows that Pd-Br bonds exhibit significant charge sharing due to the small electronegativity difference between Pd and Br (0.76), indicating covalent bonding. In contrast, no charge sharing is observed between Cs-Ag, and Cs-Br, resulting in spherical electron density distributions consistent with ionic bonding. This bonding nature is further confirmed by charge density distribution given in Figure S4 of the SI. This combination of mixed bonding situations contributes to the observed phonon anharmonicity in $Cs_2AgPdBr_5$.

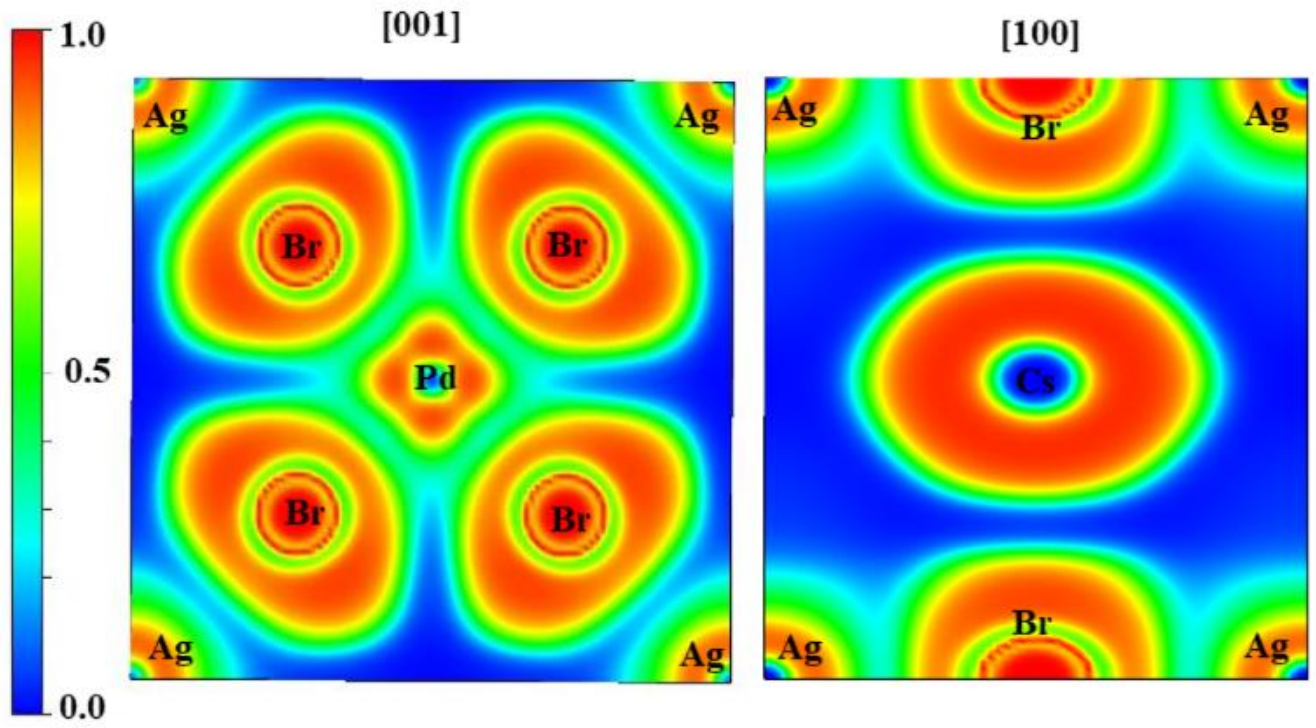

Figure 6. Visualization of 2D Electron Localization Function (ELF) of $Cs_2AgPdBr_5$.

## 3.6 Optical properties

The optical properties are crucial for evaluating a material’s potential in optoelectronic and solar cell applications. In the present work, we report the direction-dependent dielectric function, absorption coefficient, extinction coefficient, refractive index, and loss function in Figure 7 and Figure 8. The dielectric constant[90], $\mathcal{E}(\omega)$, is a complex quantity $[\mathcal{E}(\omega) = \mathcal{E}_1(\omega) + i\,\mathcal{E}_2(\omega)]$. The real part, $\mathcal{E}_1(\omega)$, represents electronic polarization, while the imaginary part, $\mathcal{E}_2(\omega)$, corresponds to electronic excitation and optical absorption. As per Figure 7(a), the static values $\mathcal{E}_1(0)$, given in Table 5, are linked to the charge carrier recombination rate, which significantly influences the overall device performance[91,92]. According to the penn model[93] $\mathcal{E}_1(0)$ has an inverse relation to the band gap value, $[\mathcal{E}_1(0) = 1+(\hbar\omega_p/E_g)^2]$. A large static dielectric constant enhances dielectric screening, reduces exciton binding energy, and mitigates the influence of charged defects, thereby facilitating efficient charge separation[94,95]. The imaginary part, $\mathcal{E}_2(\omega)$, plays a crucial role in tracking inter-band transitions and determining maximum optical absorption[40]. In Figure 7(b) we identify a threshold energy of 1.29 eV, where $\mathcal{E}_2(\omega)$ becomes non zero, representing the optical band gap.

Table 5. Calculated static dielectric constant $\mathcal{E}_1(0)$ and refractive index $n(0)$ along with exciton binding energies ($E_b$) in x/y and z direction in $Cs_2AgPdBr_5$.

| Directions | $\mathcal{E}_1(0)$ | $n(0)$ | $E_b$ (eV) |
| --- | --- | --- | --- |
| x/y | 6.46 | 2.54 | 0.085 |
| z | 4.14 | 2.03 | 0.208 |

Using these dielectric functions, we derived the absorption coefficient $\alpha(\omega)$, refractive index $n(\omega)$, extinction coefficient $\kappa(\omega)$ and energy loss function following the method given in reference[94]. As shown in Figure 7(c), the absorption coefficient $\alpha(\omega)$ along the z direction is lower than that in the x/y directions. The low-energy absorption originates from interband electronic transitions across the band gap, while higher-energy peaks arise from transitions involving deeper valence and higher conduction band states. The initial absorption peaks originate from electronic transitions from bonding-dominated valence band states to antibonding-dominated conduction band states, corresponding to the fundamental optical excitation across the band gap. Due to the localized density of states near the Fermi level, a significant absorption occurs in the visible and ultraviolet regions, with the highest absorption peak along the x/y direction appearing near 3.1 eV. The energy dependent refractive index $n(\omega)$, extinction coefficient $\kappa(\omega)$, and the energy loss function are shown in Figures 8(a), 8(b), and 8(c) respectively. The birefringence ($\Delta n$), calculated from the difference between refractive indices along x/y and z directions, quantifies optical anisotropy. The static refractive index values are 2.54 and 2.03 along x/y and z respectively, indicating strong anisotropic optical behavior. Similar trend is observed in other columnar-ordered perovskites; for instance in $Cs_2AgPdCl_5$[96]. The extinction coefficient follows a profile similar to $\mathcal{E}_2(\omega)$, with notable absorption peaks between 2.2 eV and 3.1 eV. The energy loss function shown in Figure 8(c) exhibits minimum loss (~0.2) in the visible region peaks in the loss function initial weak peaks at approximately 1.4 and 2.2 eV are attributed to low-energy interband transitions, the prominent peak observed near 3.8 eV in the x/y direction corresponds to the maximum energy loss and may be associated with plasmon resonance if it coincides with a zero crossing of the real part of the dielectric function. This feature suggests the potential of the material for plasmon-assisted optoelectronic applications, including photodetectors and solar cells[97,98]. Additionally, since exciton binding energies ($E_b$) directly affect electron-hole pair recombination rates, we estimate ($E_b$) using the Wannier exciton model[99]; $E_b = \left(\frac{\mu R_H}{m_0 \mathcal{E}_0^2}\right)(eV)$, where $R_H$ is the Rydberg constant, $\mu$ is the reduced effective mass and and $\mathcal{E}_0$ is static dielectric constant. The lower exciton binding energy values (see in Table 5) show efficient free carrier generation which is highly favorable for photovoltaic applications[100]. Our analysis of the optical properties shows that $Cs_2AgPdBr_5$ exhibits strong absorption in the visible range and promising light-harvesting capabilities, indicating its suitability for optoelectronic and photovoltaic applications.

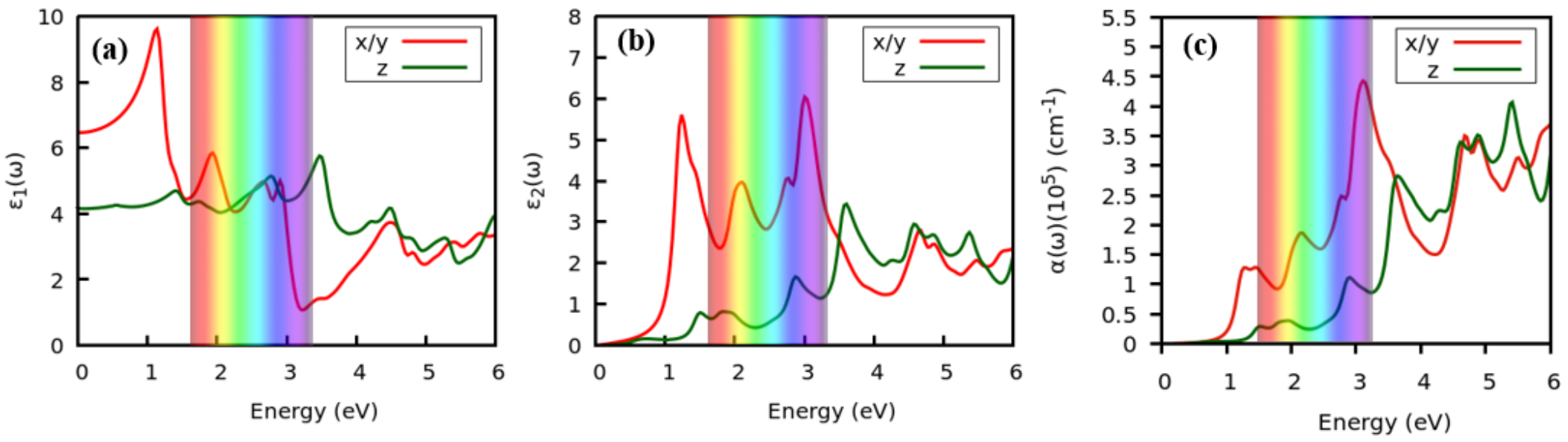

Figure 7. Computed (a) real part of dielectric, $\mathcal{E}_1(\omega)$ (b) imaginary part of dielectric. $\mathcal{E}_2(\omega)$, (c) Absorption Coefficient, $\alpha(\omega)$ for $Cs_2AgPdBr_5$.

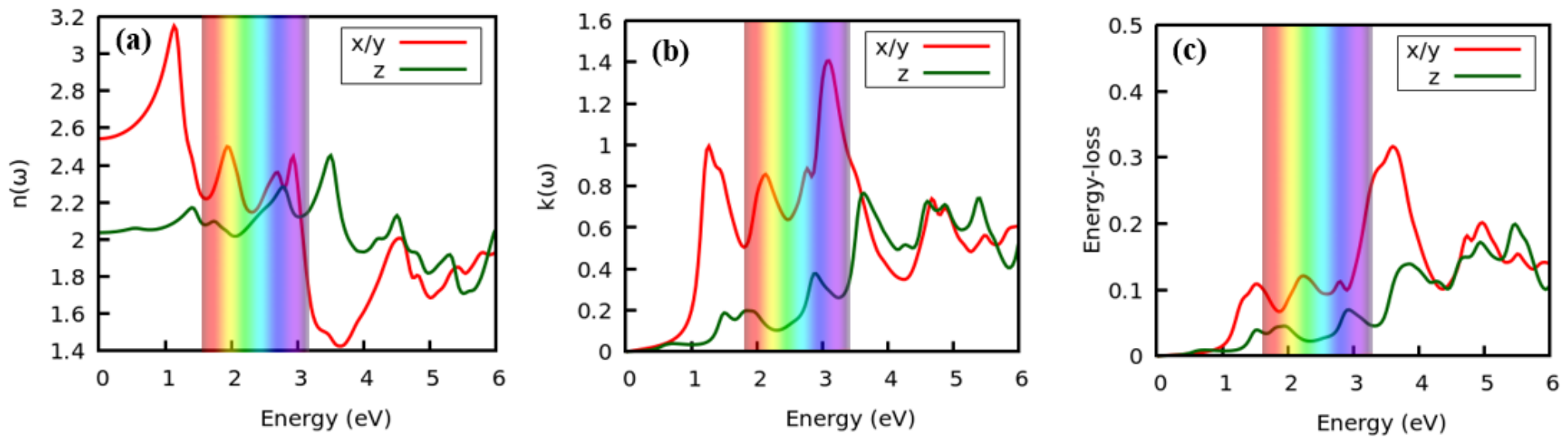

Figure 8. (a) Refractive index $n(\omega)$ (b) Extinction coefficient $\kappa(\omega)$ (c) Electron energy loss function computed for $Cs_2AgPdBr_5$.

## 3.7 Lattice Thermal Conductivity ($k_l$)

Lattice thermal conductivity ($k_l$) plays a crucial role in determining the thermoelectric performance by governing the phonon contribution to heat transport. To estimate the intrinsic lattice thermal conductivity of $Cs_2AgPdBr_5$, we employed the semi-empirical Slack model (see Equation 2), which relates $k_l$ to the Debye temperature, Gruneisen parameter, average atomic mass, and crystal volume[101].

$$k_l = \frac{A\theta_D^3 V^{\frac{1}{3}} m}{\gamma^2 N^{\frac{2}{3}} T} \tag{2}$$

Here, $k_l$ is mainly governed by the Debye temperature ($\theta_D$), the number of atoms per unit cell (N), the Gruneisen parameter ($\gamma$), temperature (T), volume (V), average molar mass per atom (m), and a constant (A). The Debye temperature and Gruneisen parameter are obtained from the calculated elastic constants (see Supporting Information). The calculated values of ($\theta_D$) = 138.36 K and $\gamma = 1.66$ indicate relatively soft lattice vibrations and moderate anharmonicity, both of which favor reduced phonon transport. Figure 9(a) presents the temperature dependence of the calculated lattice thermal conductivity together with the Cahill minimum thermal conductivity.[102]

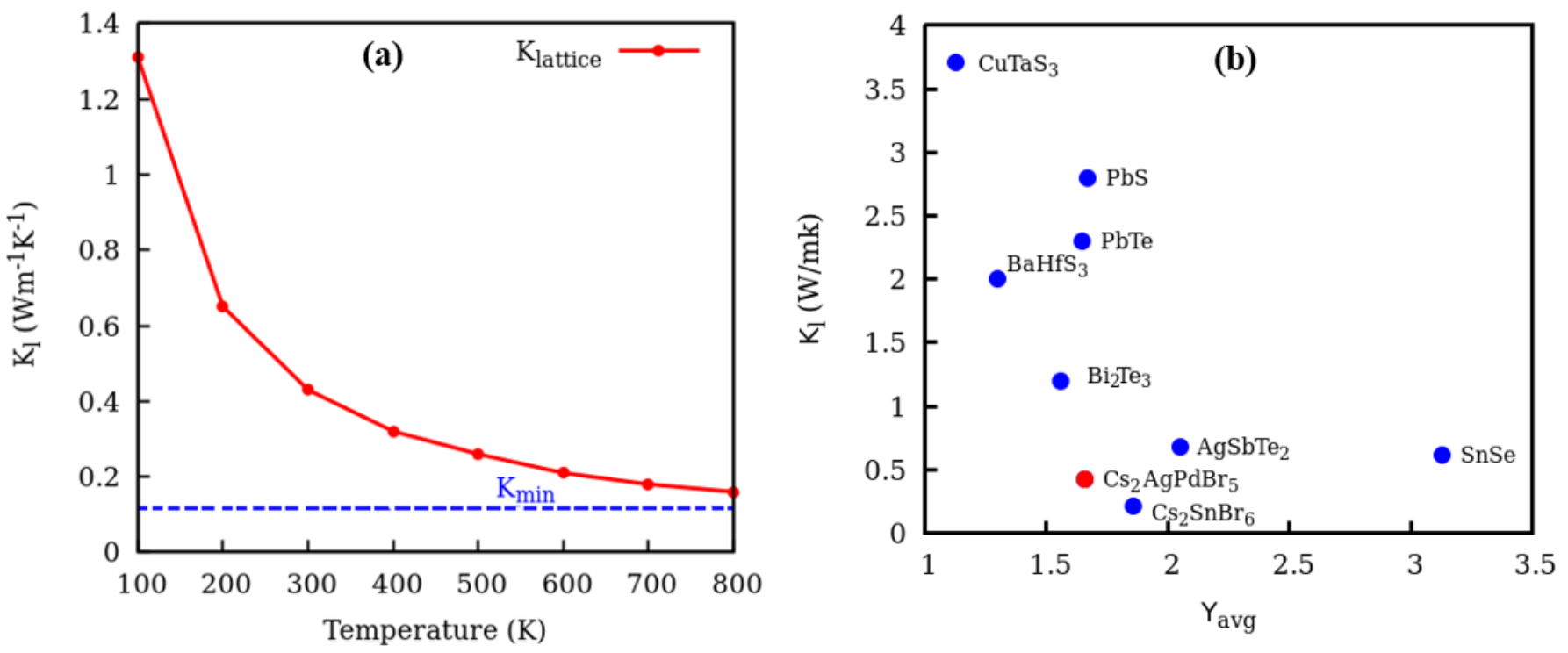

Figure 9. (a) Lattice thermal Conductivity ($k_l$) of $Cs_2AgPdBr_5$ as a function of temperature. (b) Comparison of the lattice thermal conductivity at 300 K with average Gruneisen parameter for selected compounds.

At room temperature, the lattice thermal conductivity of $Cs_2AgPdBr_5$ is only 0.43 W/mK, which is remarkably low for a crystalline inorganic semiconductor. This behavior can be attributed to the combination of a low Debye temperature (138.36 K) and a relatively large Gruneisen parameter (1.66), indicating soft lattice vibrations and enhanced anharmonic phonon scattering. As shown in Figure 9(a), the lattice thermal conductivity decreases approximately as $T^{-1}$, consistent with Umklapp phonon scattering dominating heat transport at elevated temperatures. At high temperatures, the calculated $k_l$ approaches the minimum thermal conductivity predicted by the Cahill model, indicating that phonon transport is approaching its theoretical lower limit. Electronic and lattice thermal conductivity variation with temperature is represented in Figure S6 of the SI. Figure 9(b) further demonstrates that the room-temperature lattice thermal conductivity of $Cs_2AgPdBr_5$ is substantially lower than that of several well-known thermoelectric materials, highlighting its potential for thermoelectric applications.

## 3.8 Thermoelectric Coefficients

In order to assess the thermoelectric performance of $Cs_2AgPdBr_5$, we evaluated the transport coefficients such as Seebeck coefficients, electrical conductivity, and thermal conductivity. The transport properties are discussed below.

**Seebeck coefficient –** Figure 10(a) depicts the Seebeck coefficient of $Cs_2AgPdBr_5$ with variation in the chemical potential at 300 K, 500 K, and 800 K. Here, the chemical potential imitates the doping in the system without any effect of doping on the crystal structure and electronic band structure. The positive and negative chemical potentials indicate n-type doping and p-type doping, respectively. An increase in chemical potential causes increase in carrier concentration as shown in the Figure 11. As depicted in Figure 10(a), The maximum Seebeck coefficient is computed to be 617 $\mu VK^{-1}$ for n-type doping at 300 K. However, for p-type doping, the Seebeck coefficient is enhanced to be 772 $\mu VK^{-1}$. The significant increase in the Seebeck coefficient for p-type doping as compared to n-type doping is caused by the heavy holes as compared to electrons as given in the Table 2. These values are reduced further with increase in temperature and reached to 241 $\mu VK^{-1}$ and 307 $\mu VK^{-1}$ for p-type and n-type doping, respectively at 800 K. The increase in carrier concentration reduces the Seebeck coefficient further. These obtained values of Seebeck coefficient are higher than other well-known thermoelectric materials such as $Cs_2InAgCl_6$(199 μV/K at 300K)[103], $Cs_2PdI_6$(148 μV/K at 300K)[33], $BiGaO_3$ (178 μV/K at 800K)[104], $Cs_2TiCl_6$ (173 μV/K at 300K )[46], $Cs_2TeBr_6$ (189.1 μV/K at 300K)[105], $Cs_2PtI_6$(139 μV/K at 500K)[9], $K_2GeMnBr_6$ (380 μV/K at 800K)[106].

**Electrical and electronic thermal conductivity –** Figure 10(b) shows the electrical conductivity per unit relaxation time ($\sigma/\tau$) as function of chemical potential at 300 K, 500 K, and 800 K. As opposed to the Seebeck coefficient, $\sigma/\tau$ increases with increase in chemical potential for both type of doping. However, these values of $\sigma/\tau$ decreases with increase in temperature. In particular, maximum value of $\sigma/\tau$ obtained for p-type as compared to n-type is found to be $8.1\times10^{19}$, $7.93\times10^{19}$ and $7.57\times10^{19}$ $\Omega^{-1}m^{-1}s^{-1}$ at 300, 500 and 800 K at chemical potential ~ $\mu=1.2$ eV respectively. The electronic thermal conductivity per unit relaxation time ($\kappa_e/\tau$) as function of chemical potential is displayed in the Figure 10(c). Following the Wiedemann-Franz law, the $\kappa_e/\tau$ increases with increase in $\sigma/\tau$ as the chemical potential increases with increase in temperature. These values are enhanced further as the thermal energy of carriers increases and maximum value of $\kappa_e/\tau$ obtained for p-type as compared to n-type is found to be, $5.7\times10^{14}$, $8.80\times10^{14}$ and $1.25\times10^{15}$ $W\ m^{-1}K^{-1}s^{-1}$ at 300, 500 and 800 K at chemical potential $\mu=1.2$ eV respectively.

**Thermoelectric power factor** - Thermoelectric power factor quantifies the power generated by a material. Figure 10(d) depicts the thermoelectric power factor per unit relaxation time ($PF/\tau$) as function of chemical potential at 300 K, 500 K, and 800 K. Due to trade-off behavior between Seebeck coefficient and electrical conductivity, $PF/\tau$ initially increases with increase in chemical potential and achieves maxima for both type of doping. The p-type doping causes higher $PF/\tau$ than n-type doping as the electrical conductivity for p-type doping is higher than n-type doping within $\mu=0.3$ eV window. Specifically, $PF/\tau$ reached to be $1.28\times10^{11}$ and $1.5\times10^{11}$ ($Wm^{-1}K^{-2}s^{-1}$) at 300 K and 800 K, respectively. Going beyond this doping window, the n-type doping shows excellent improvement in PF to be $3.11\times10^{11}$ ($Wm^{-1}K^{-2}s^{-1}$) at 300 K and $\mu=1.6$ eV (carrier concentration ~$8.7\times10^{21}$ $cm^{-3}$), which further enhanced to be $4.08\times10^{11}$ ($Wm^{-1}K^{-2}s^{-1}$) at 800 K and $\mu=1.5$ eV (~$8.1\times10^{21}$ $cm^{-3}$).

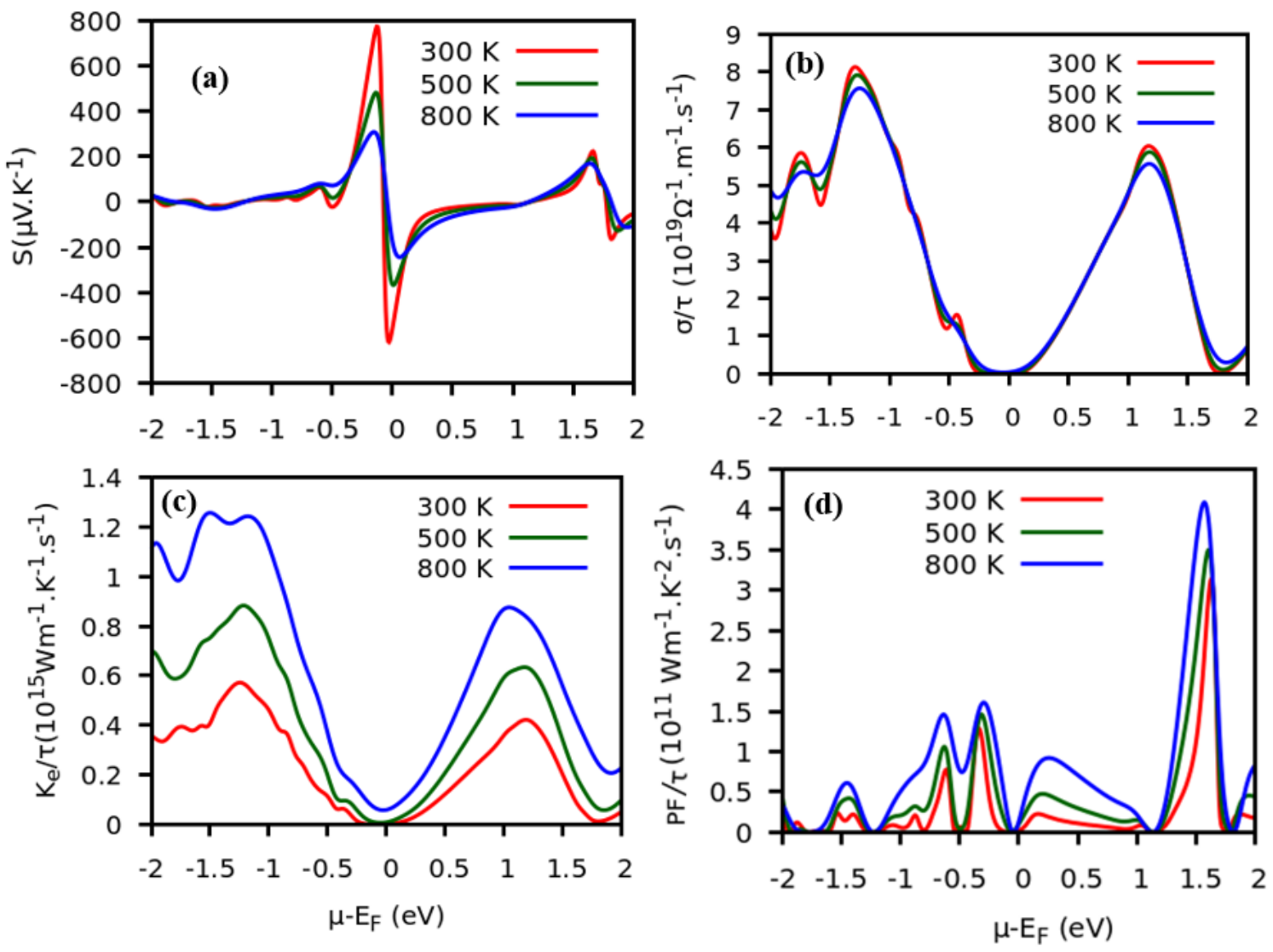

Figure 10. Thermoelectric coefficients namely (a) Seebeck coefficient (S), (b) electrical conductivity ($\sigma/\tau$), (c) Electronic thermal conductivity ( $\kappa_e/\tau$), and (d) Power factor ($S^2\sigma/\tau$) as a function of chemical potential and temperature for $Cs_2AgPdBr_5$ halide perovskite.

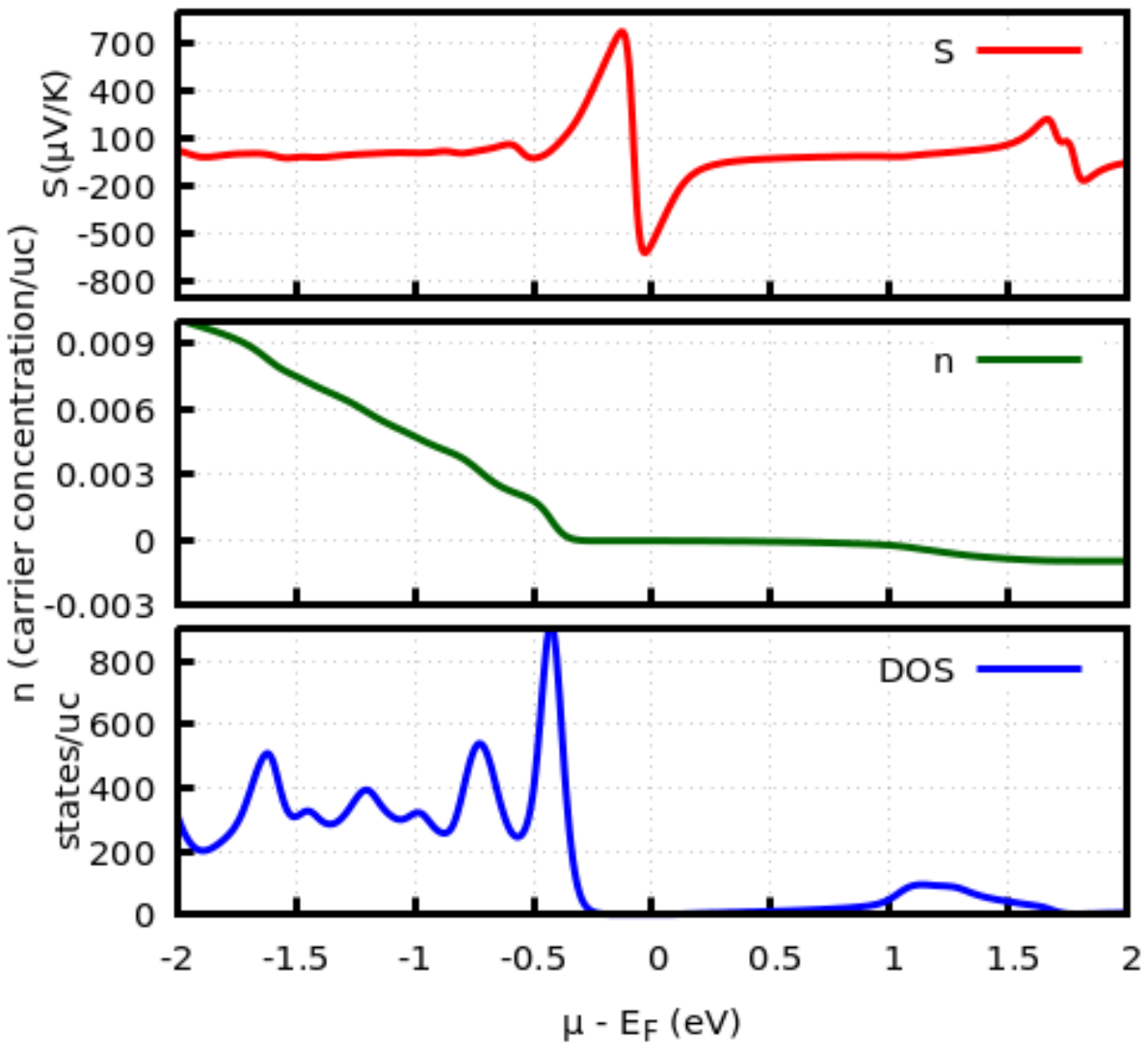

Figure 11. Variation of Seebeck coefficient (S), carrier concentration (n/uc) and volumetric density of states (DOS) at 300K with respect to chemical potential for $Cs_2AgPdBr_5$.

## 3.9 Figure of merit (ZT)

An essential criterion for assessing the effectiveness of materials for thermoelectric devices is the figure of merit (ZT). The heat conversion efficiency that a thermoelectric device may achieve is measured by this dimensionless parameter, figure of merit, $ZT = S^2 \sigma T/k$. Since, the carrier relaxation time is not explicitly determined in the above shown transport properties, we employed the constant relaxation time approximation approach following the literature report reference[9]. Here a relaxation time $1 \times 10^{-14}$ sec is taken at 300 K and its variation with temperature is approximated as $\tau_{(T)}=\tau_{300}(300)/T$ where T is the temperature in Kelvin. Accordingly, the relaxation time at 500 K and 800 K reduces to $6 \times 10^{-15}$ sec and $3.75 \times 10^{-15}$ sec, respectively. With these relaxation times, Figure 12 shows the variation in ZT against the chemical potential and at various temperatures. At room temperature, ZT attains a maxima for n-type doping 0.809 at the chemical potential 1.64 eV and carrier concentration ($\sim 7 \times 10^{21}$ $cm^{-3}$). This ZT value goes down to 0.744 and 0.653 at 500 K and 800 K, respectively. For p-type doping ZT values are found to be 0.408(at -

0.32 eV, ~ $2×10^{21}$ $cm^{-3}$), 0.565 (at -0.28eV, ~ $4×10^{21}$ $cm^{-3}$) and 0.631(at -0.25 eV, ~ $5×10^{21}$ $cm^{-3}$) at 300 K, 500 K, and 800 K, respectively (Figure 12). The high ZT values for n-type doping are mainly governed by high value of Seebeck coefficient and low thermal conductivity. Here it is worth mentioning that the reported ZT values for $Cs_2AgPdBr_5$ are comparable to other state of art good thermoelectric materials namely $RbGeI_3$ (0.95 at 300 K)[107], $K_2CuSbBr_6$ (0.76 at 300K)[108], $K_2CuSbI_6$ (0.63 at 300K)[108], $Rb_2ScTlI_6$ (0.9 at 300K)[45], BiGaO3 (0.49 at 300K)[104], GeSe (1.15 at 300K)[109], $ZrSe_2$ (ZT=0.9 at 300K)[11], $Mn_3Si_2Te_6$(0.605(p) at 500K)[110], $CsSnCl_3$ (0.96 at 500K)[111] and $Ba_2SbTaO_6$ (1.10(p) at 800K)[7].

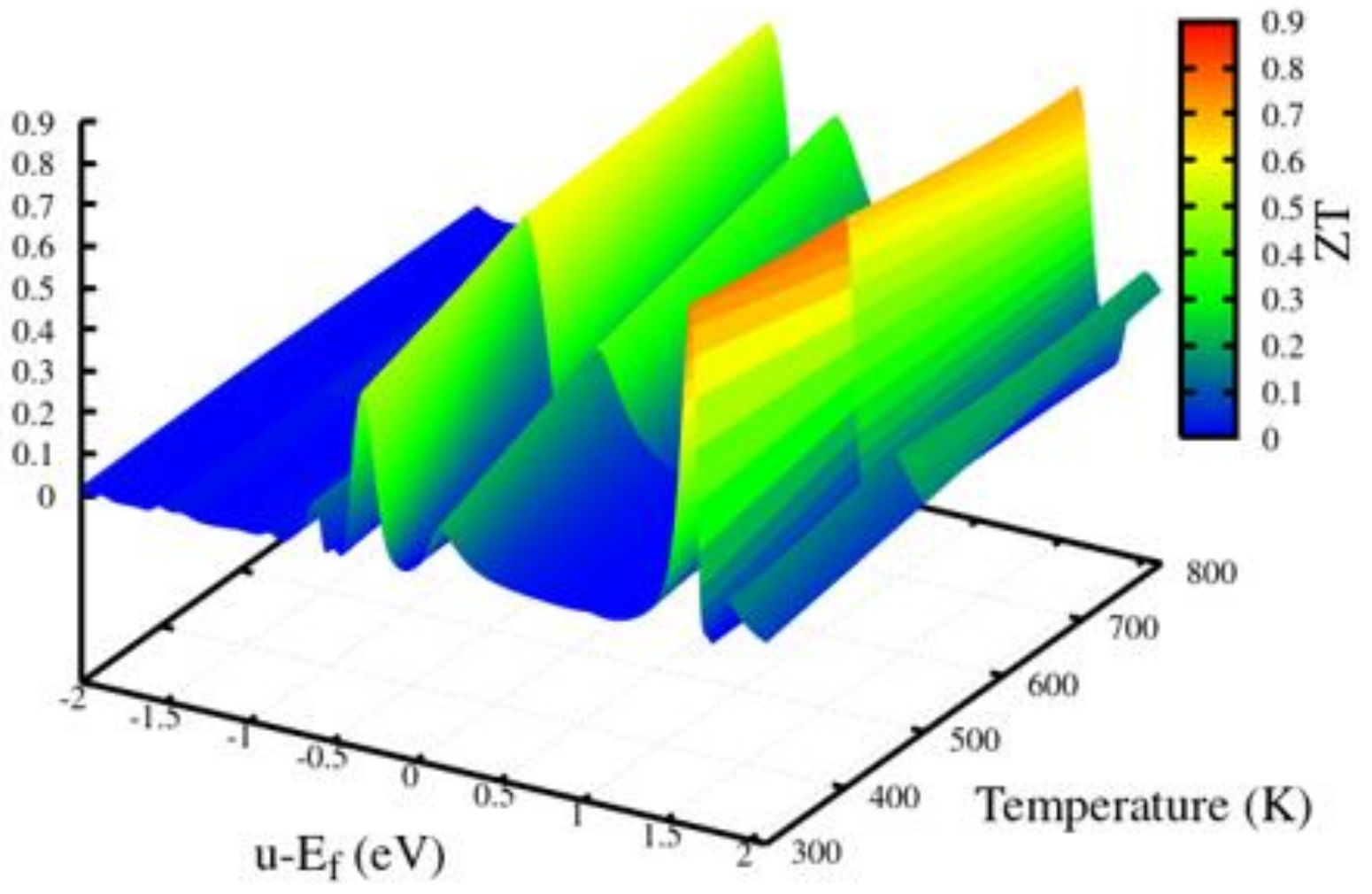

Figure 12. Thermoelectric figure of Merit (ZT) for $Cs_2AgPdBr_5$ as a function of chemical potential at different temperature.

## 4. Conclusions

In summary, we have computed the structural, electronic, mechanical, optical, and thermoelectric properties of $Cs_2AgPdBr_5$, which is a columnar-ordered halide perovskite. This perovskite is found to be mechanically stable because of satisfying the Born stability criteria, while perovskite stability is also confirmed by Goldschmidth tolerance and octahedra factor. Our calculated HSE06 band gap 1.35 eV. Ductile and anisotropic nature is confirmed by Pugh's, Poisson ratio and universal anisotropy parameter, respectively. We determined that the hybridization of cation and anion results in antibonding states (positive pCOHP) just below the Fermi level. Weakening of bonds and induction of structural deformation in $Cs_2AgPdBr_5$ leads to lattice anharmonicity which also suppresses the lattice thermal conductivity. At 300 K the value of $\kappa_l$ is found to be 0.43 $Wm^{-1}K^{-1}$. Using phonon dispersion curves it is observed that present perovskite exhibits intense anharmonic vibrations due to the strong coupling of heat-carrying acoustic phonon modes with low-energy optical phonon modes. Maximum absorption coefficient up to $4.4x10^5$ $cm^{-1}$ is obtained in the visible region. Further along with low $k_l$, band degeneracy, lattice anharmonicity this perovskite manifests high thermoelectric performance in both n-type and p-type doping at 300, 500, 800 K temperature, ZT values are 0.809 (at 1.64 eV, ~ $7×10^{21}$ $cm^{-3}$), 0.744 (at 1.63 eV, ~ $7×10^{21}$ $cm^{-3}$), 0.653 (at 1.59 eV, ~ $6.5×10^{21}$ $cm^{-3}$) and 0.408 (at -0.32 eV, ~ $2×10^{21}$ $cm^{-3}$), 0.565 (at -0.28 eV, ~ $4×10^{21}$ $cm^{-3}$), 0.631 (at -0.25 eV, ~ $5×10^{21}$ $cm^{-3}$), respectively.

## 5. Acknowledgements

Authors gratefully acknowledge the computational resources provided by the Paramrudra High-Performance Computing (HPC) facility at the Inter-University Accelerator Centre (IUAC) New Delhi, C-DAC Pune, and University of Ulsan.

## 6. Conflict of Interest

The authors declare that they have no known competing financial interest of personal relationships that could have appeared to influence the work reported in this paper.

# Supplementary Information

I. Goldschmidt tolerance factor (t), octahedral factor ($\mu_{oct}$), New tolerance factor ($T_N$)

II. Detail of Mechanical property calculation using various formula for $Cs_2AgPdBr_5$

III. Phase Diagram analysis and simulated XRD pattern, Particular orbital contribution of $Cs_2AgPdBr_5$

IV. Charge density distribution, 2D visualization of mechanical parameters and lattice thermal conductivity variation with temperature of $Cs_2AgPdBr_5$

## I .) Goldschmidt tolerance factor (t) and octahedral factor ($\mu_{oct}$), New tolerance factor ($Ͳ_N$)

Goldschmidt tolerance factor[1] (t), octahedral factor[2] ($\mu_{oct}$) are measures the perovskite stability , further we also report new tolerance factor[3] ($Ͳ_N$) , determine using the following relations

$$t = \frac{R_{cs}+R_{Br}}{\sqrt{2}\left(\frac{R_{Ag}+R_{Pd}}{2}+R_{Br}\right)} , \quad \mu_{oct} = \frac{\frac{R_{Ag}+R_{Pd}}{2}}{R_{Br}} , \quad Ͳ_N = \frac{R_{Br}}{\frac{R_{Ag}+R_{Pd}}{2}} - n_{Cs}\left(n_{Cs} - \frac{R_{Cs}/\frac{R_{Ag}+R_{Pd}}{2}}{\ln\left(R_{Cs}/\frac{R_{Ag}+R_{Pd}}{2}\right)}\right)$$

here $R_{cs}$, $R_{Ag}$, $R_{Pd}$, $R_{Br}$, $n_{Cs}$ are the Shannon radii of Cs, Ag. Pd, halogen Br and oxidation state of Cs cation respectively, reported range of t and $\mu_{oct}$ are $0.8 \leq t \leq 1.0$ and $0.29 \leq \mu_{oct} \leq 0.55$ for stable perovskite and new tolerance factor, $Ͳ_N < 4.18$, this range may be little bit deviate for Columnar-ordered halide perovskites due to defects.

## II.) Detail of Mechanical property calculation using various formula for $Cs_2AgPdBr_5$

The Thermo_pw code is used in this work to determine the elastic constants. Bulk Modulus (B) is a measure of the volumetric elasticity of a material, young’s modulus (E) is a measure of the stiffness of a material, shear modulus (G) is a measure of the rigidity of a material. These moduli are computed using the following relations[4], According to Voigt-Reuss-Hill approximation[5], bulk and shear modulus are the average of voigt ( $B_v$ , $G_v$) and Reuss ($B_R$ , $G_R$) moduli

$$B = \frac{B_v + B_R}{2} , \qquad G = \frac{G_v + G_R}{2}$$

$$B_R = \frac{2(C_{11}+C_{12}) + C_{33}+4\,C_{13}}{9} , \quad B_v = \frac{C^2}{M} = \frac{(C_{11}+C_{12})\,C_{33} - 2{C^2}_{13}}{(C_{11}+C_{12})+2C_{33}-4\,C_{13}}$$

$$G_v = \frac{1}{30}(M + 3C_{11} - 3C_{12} + 12C_{44} + 6C_{66})$$

$$G_R = 15/[\left(\frac{18B_v}{C^2}\right) + \frac{6}{C_{11}-C_{12}} + \frac{6}{C_{44}} + \frac{3}{c_{66}}]$$

Further all other parameters Young’s modulus (E), Poisson’s ratio ($v$ ), Kleinman’s parameter (ᵹ),

transverse ($V_t$), longitudinal ($V_l$) wave velocity and their average wave velocity ($V_m$), Machinability index; $u_m$, Universal anisotropy ($A^U$) , Vicker hardness ($H_v$) and Melting temperature calculated as per the following relations

$$E = \frac{9\,BG}{3B + G} \; , \quad v = \frac{3B - 2G}{2(3B + G)} , \qquad \text{ᵹ} = \frac{(C_{11} + 8C_{12})}{7C_{11} + 2C_{12}}$$

$$V_t = \left(\frac{G}{\rho}\right)^{1/2} , V_l = \left(\frac{4G + 3B}{3\rho}\right)^{1/2} , V_m = \left(\frac{1}{3}\left(\frac{2}{V_l^3} + \frac{1}{V_t^3}\right)\right)^{-1/3} , u_m = \frac{B}{C_{44}}$$

$$A^U = 5\frac{G_v}{G_R} + \frac{B_v}{B_R} - 6 \; , \quad H_v = 2(K^2 . G)^{0.585} - 3 \; , \quad \mathrm{K = B/G}$$

$$T_{melting} = 354K + 4.5\left(\frac{Kelvin}{GPa}\right)(2C_{11} + C_{33})/3$$

## III.) Phase Diagram analysis and simulated XRD pattern of $Cs_2AgPdBr_5$

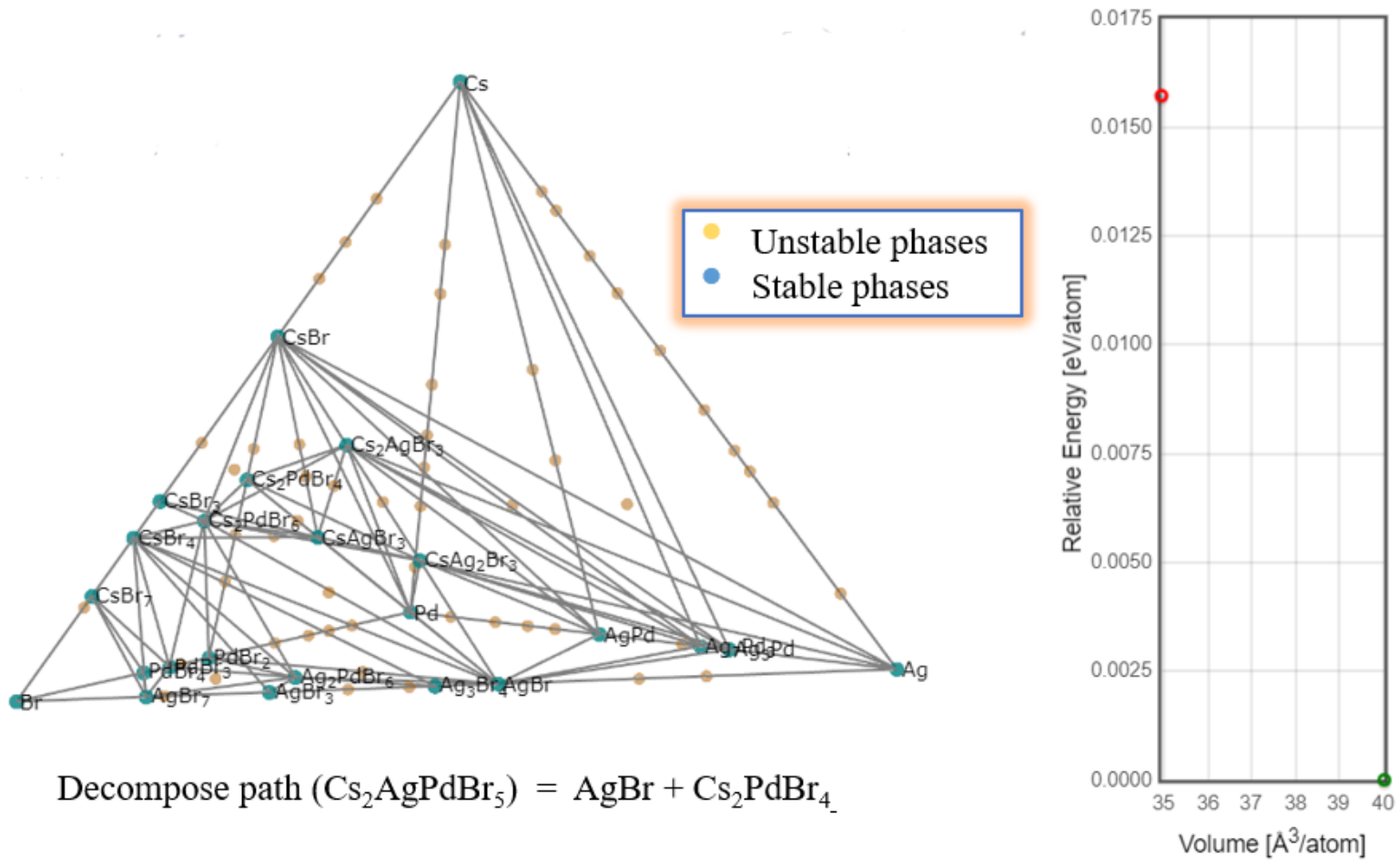

Figure S1. (a) Phase diagram analysis of $Cs_2AgPdBr_5$ systems, with appropriate hull distance 0.016 eV/atom represent in Fig(b) obtained using OQMD database

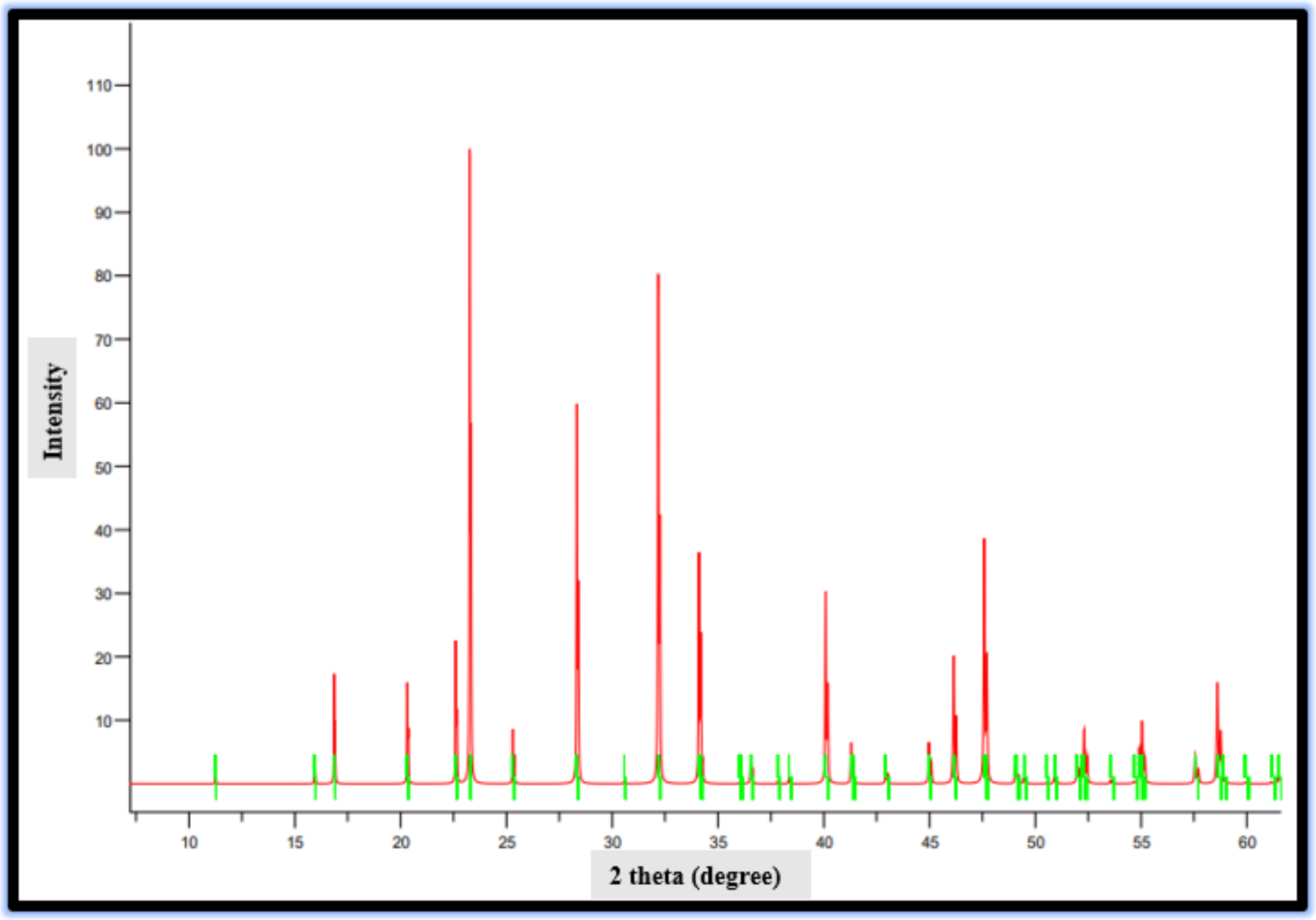

Figure S2 : Simulated XRD pattern of $Cs2AgPdBr_5$ using DFT visualized by Vesta

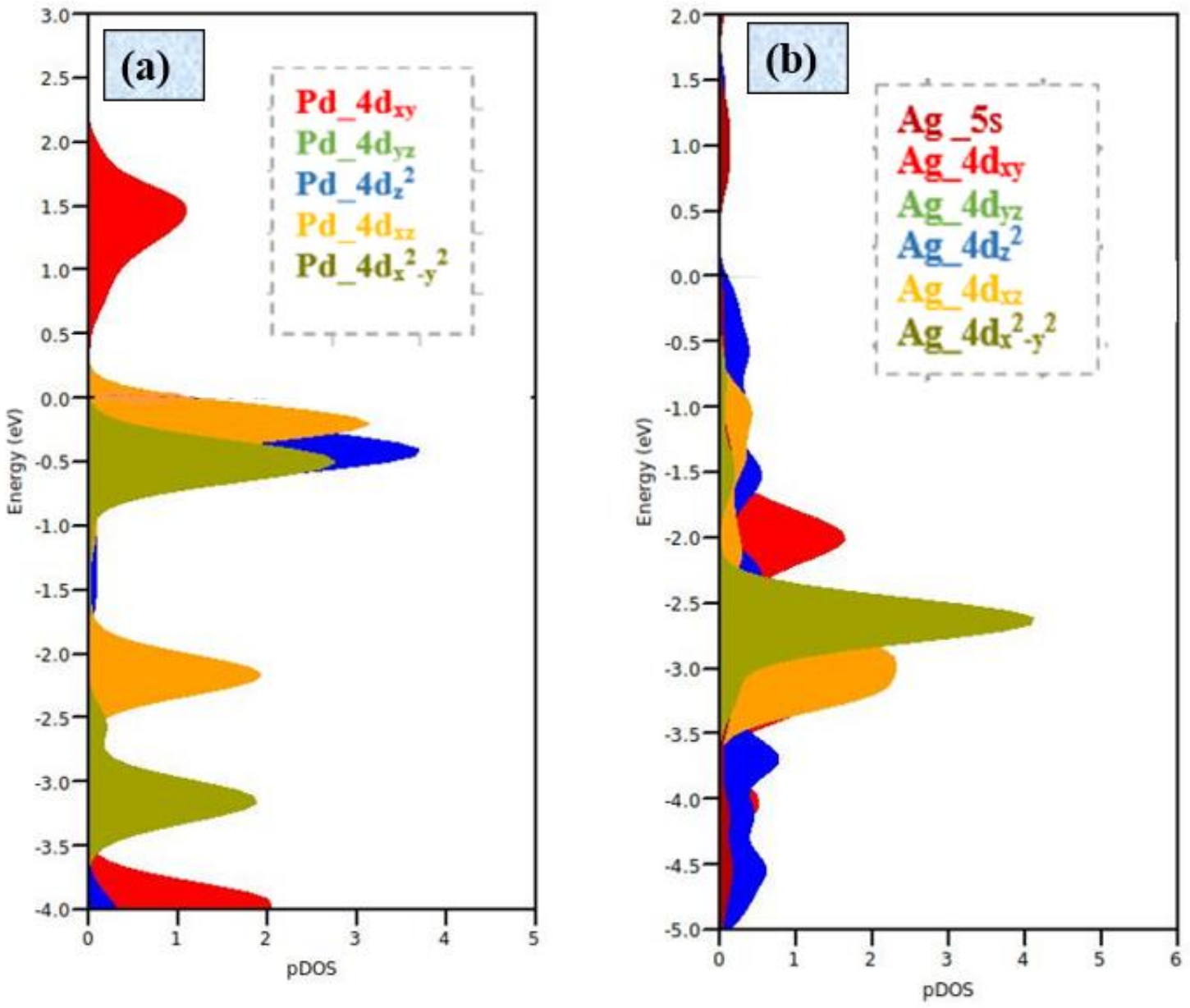

Figure S3. (a) Particular orbital analysis of, (a) Pd and (b) Ag contributing in VBM and CBM of $Cs2AgPdBr_5$

**IV.)** Charge density distribution, 2D visualization of mechanical parameters and lattice thermal conductivity variation with temperature of $Cs_2AgPdBr_5$

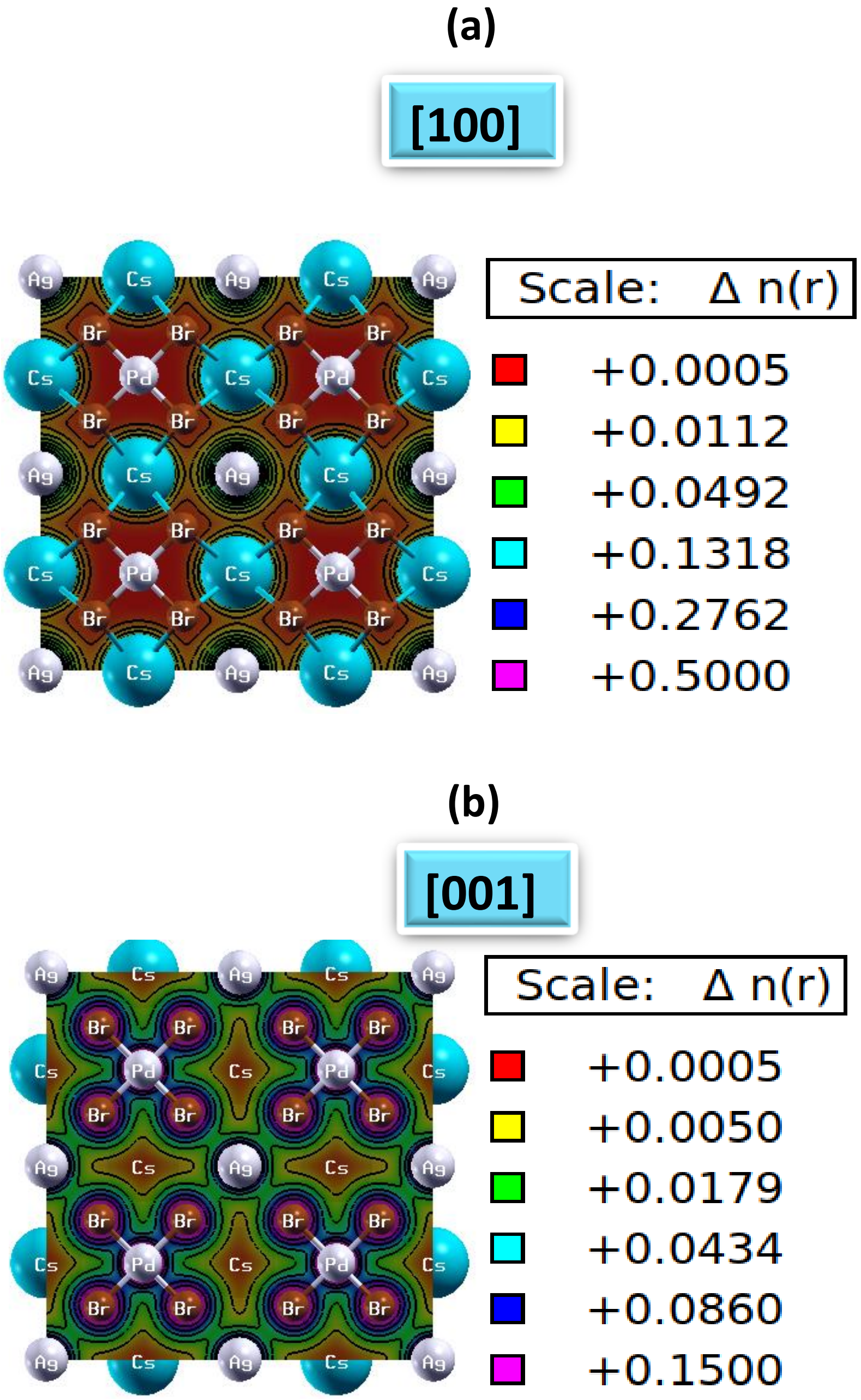

Figure S4. (a) Charge density distribution of $Cs2AgPdBr_5$ systems in (a) (100) and (b) (001) planes, in scale pink and red colour specify the maximum and minimum charge accumulation respectively.

(a)

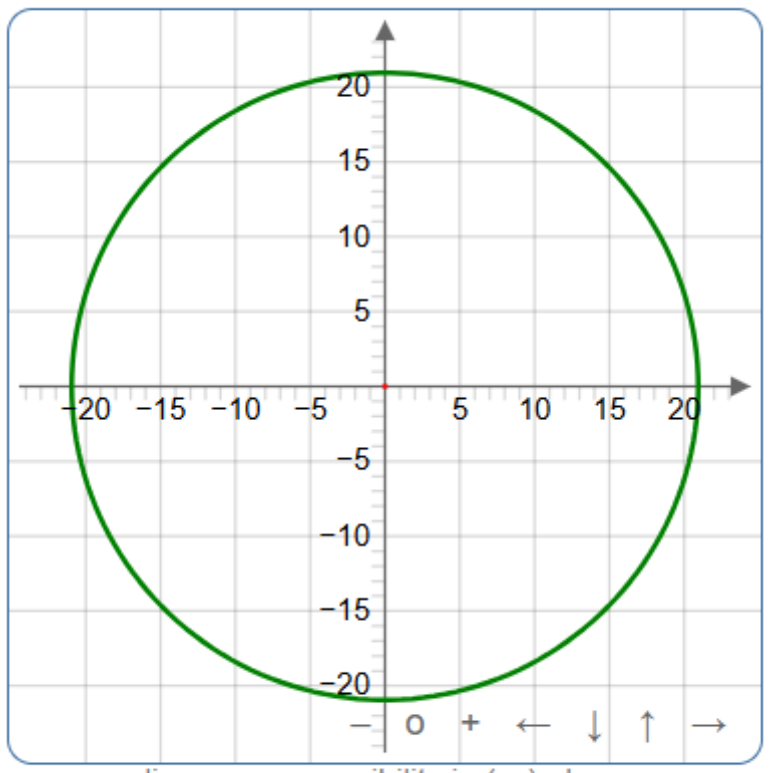

linear compressibility in (xy) plane

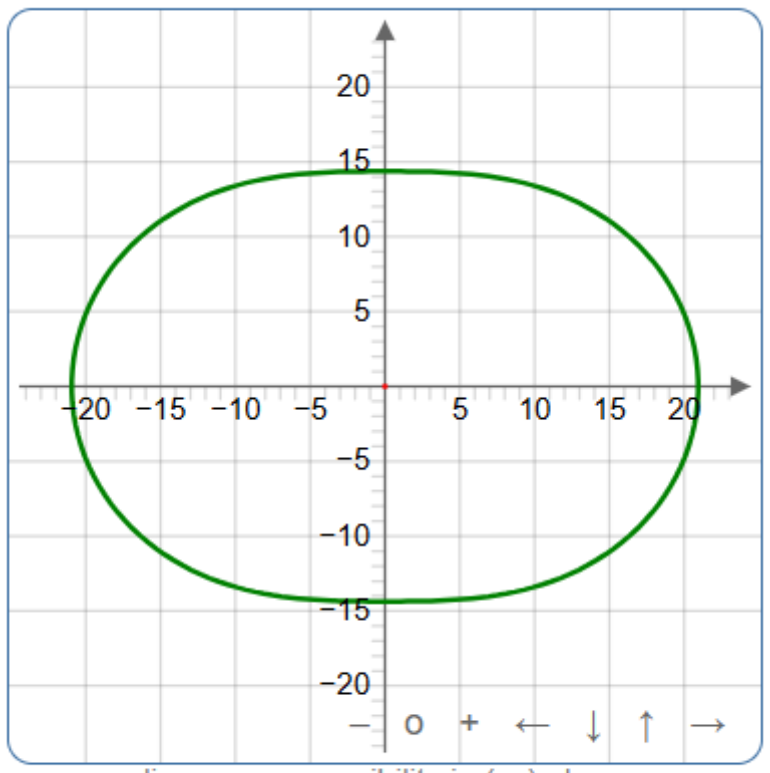

linear compressibility in (xz) plane

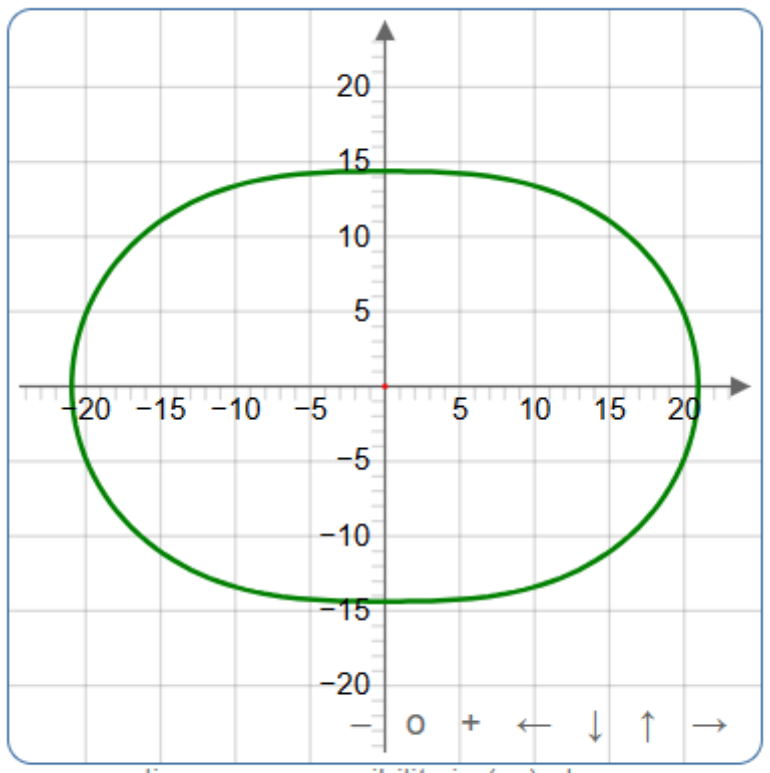

linear compressibility in (yz) plane

(b)

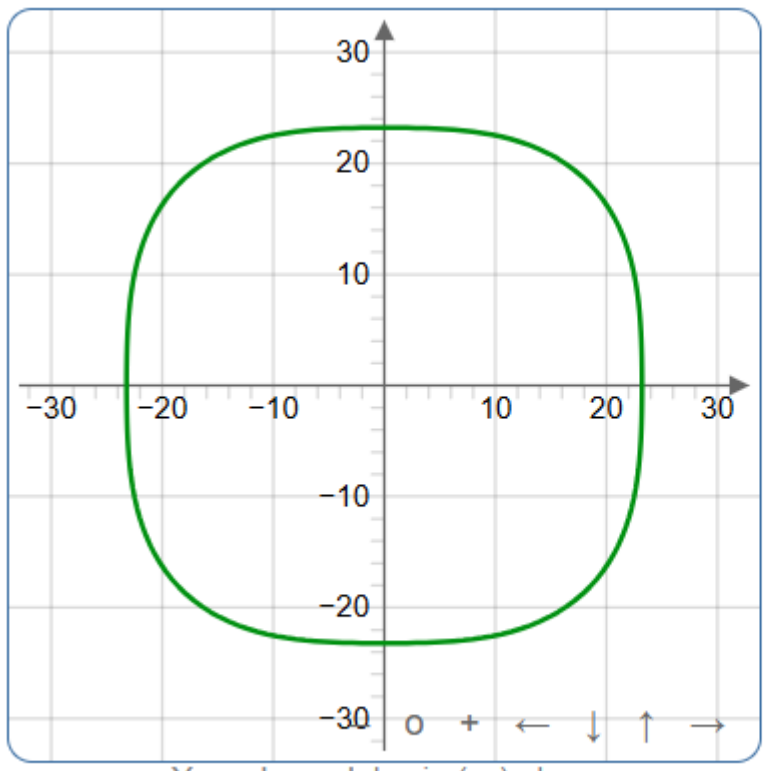

Young's modulus in (xy) plane

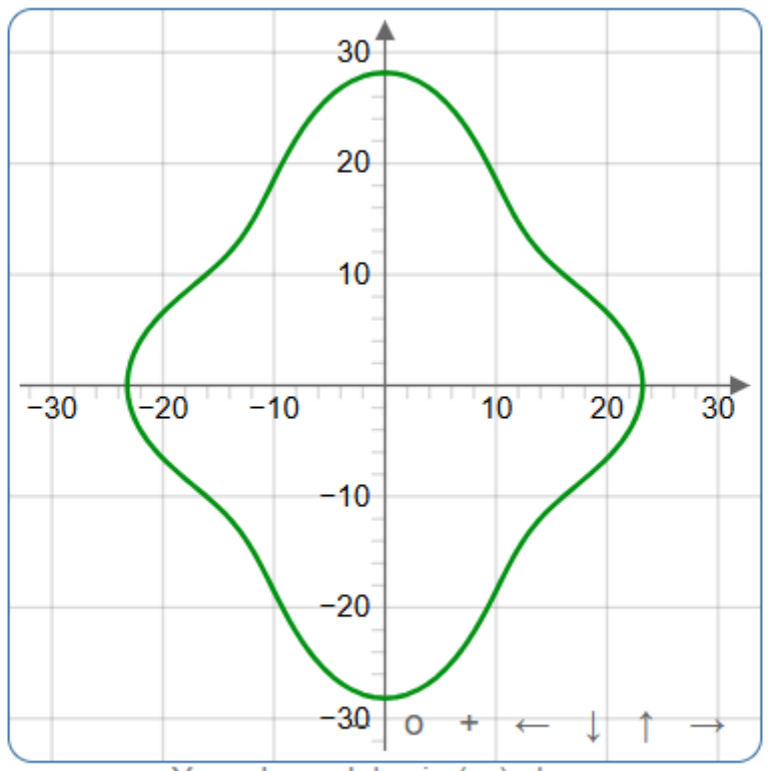

Young's modulus in (xz) plane

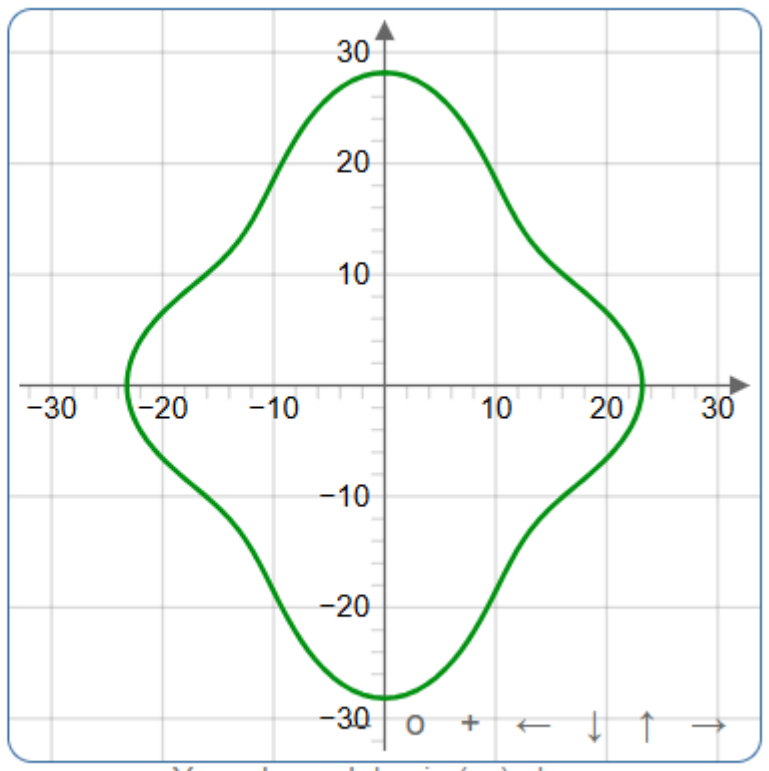

Young's modulus in (yz) plane

(c)

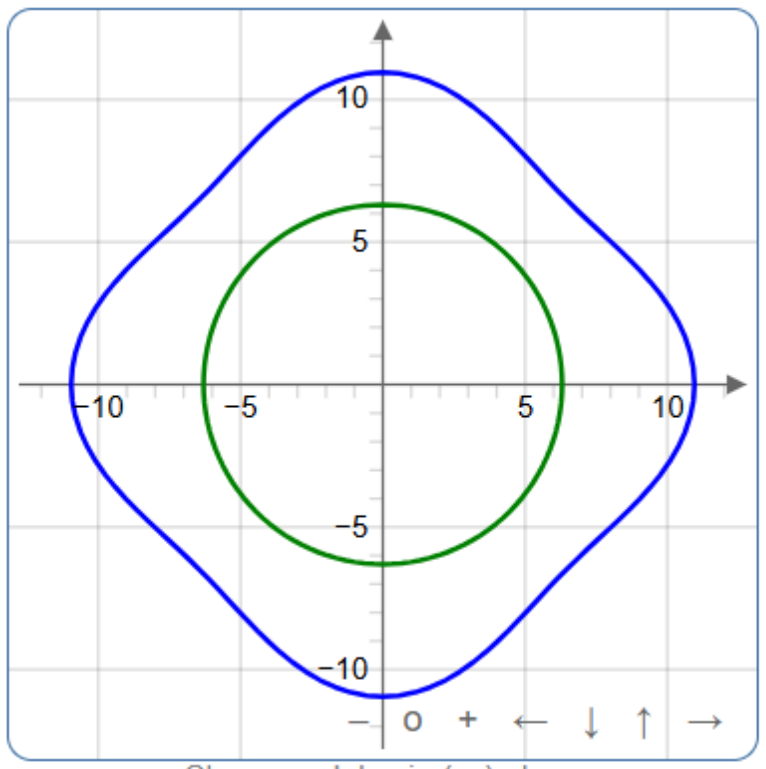

Shear modulus in (xy) plane

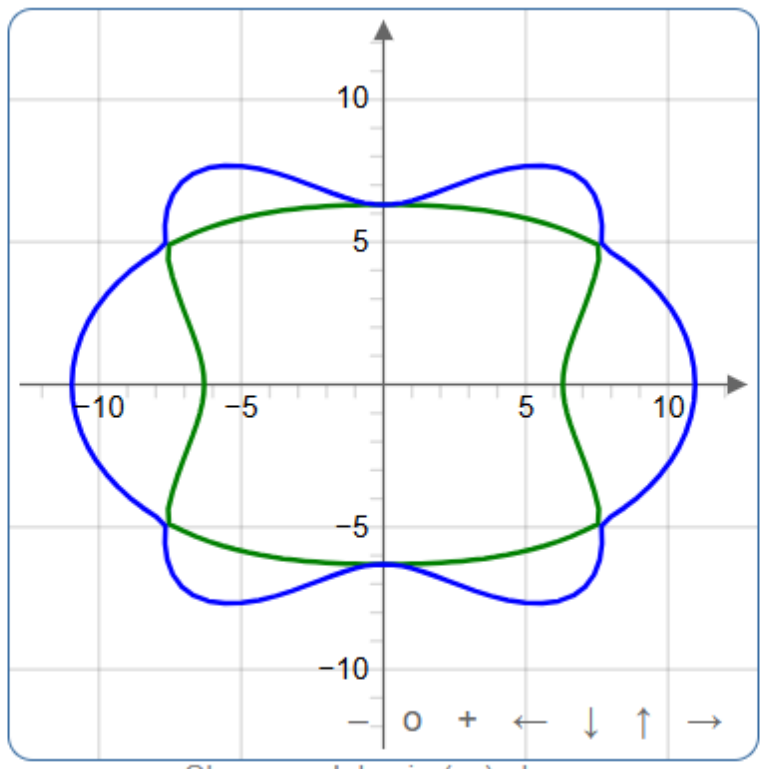

Shear modulus in (xz) plane

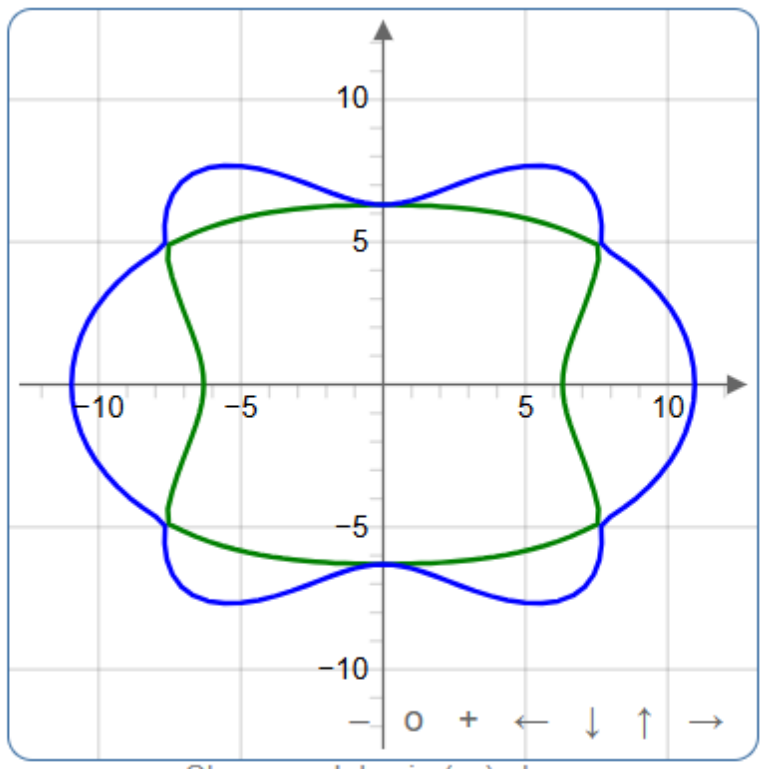

Shear modulus in (yz) plane

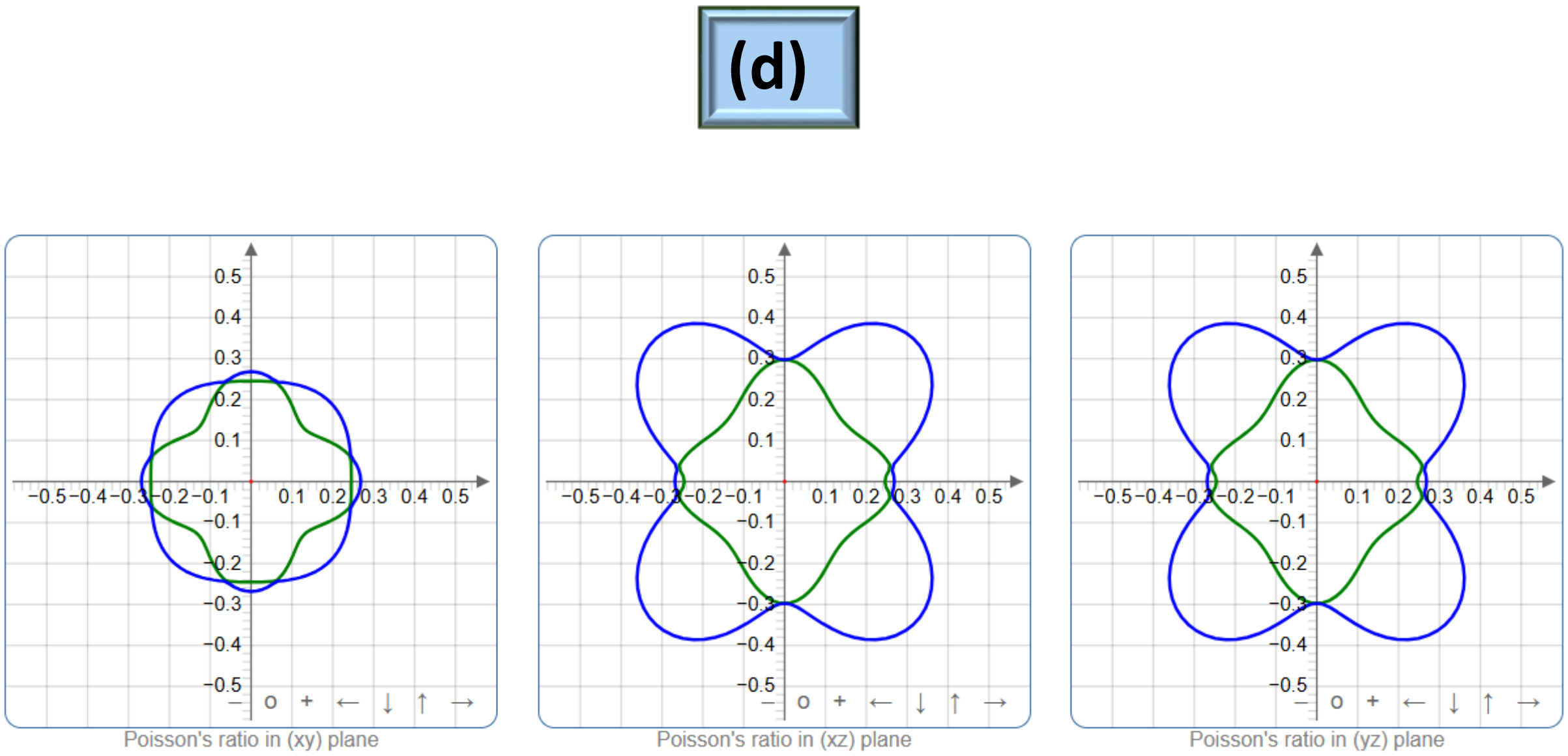

Figure S5. Spatial dependence (2D visualization) of (a) linear compressibility, (b) Young’s modulus, (c) Shear modulus and, (d) Poisson’s ratio

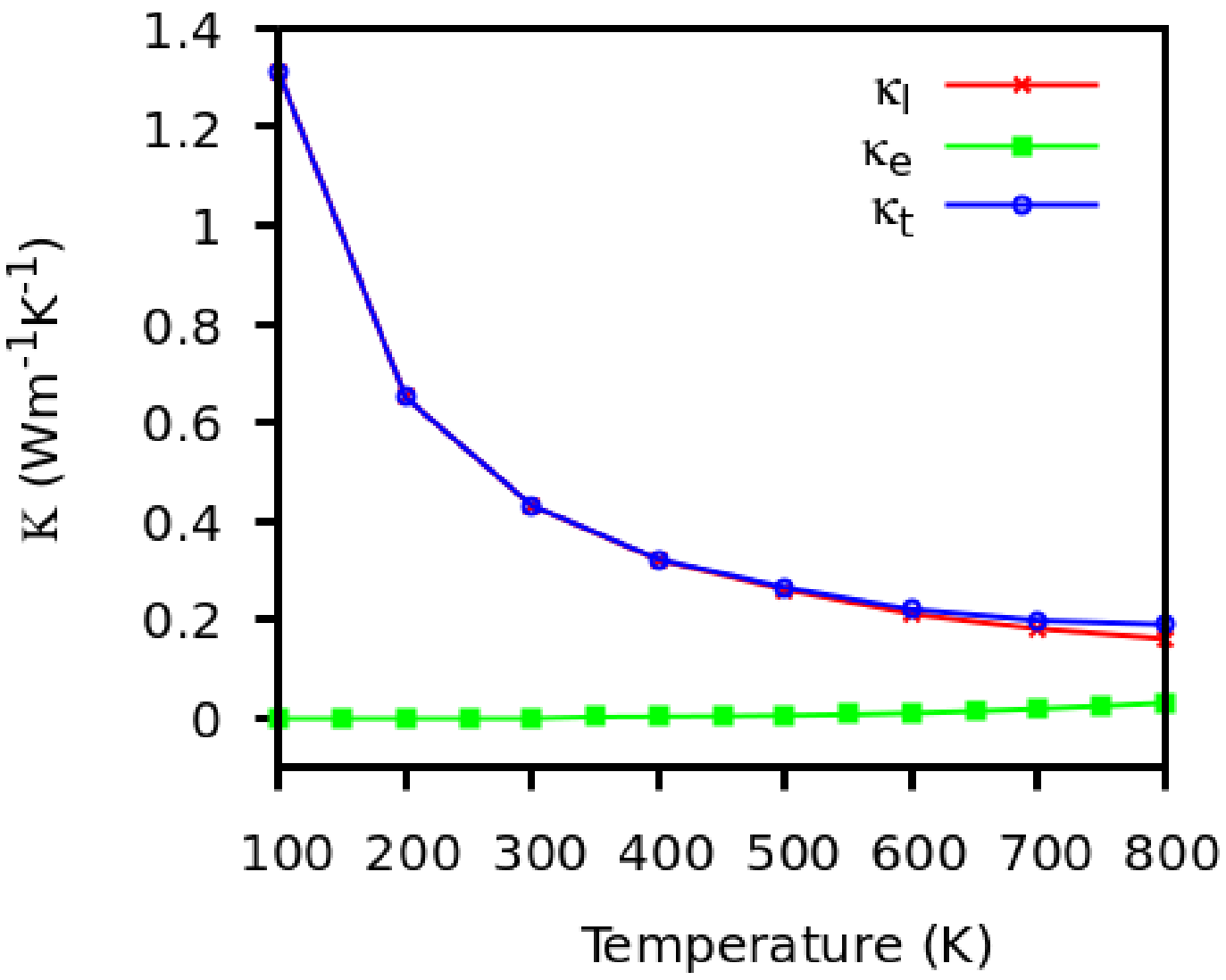

Figure S6. (a) Lattice ($k_l$), electronic ($k_e$), and total thermal conductivity ($k_t$) variation with temperature of $Cs2AgPdBr_5$ system.